\documentclass[a4paper,11pt]{article}
\pdfoutput=1

\usepackage{jcappub}
\usepackage{lineno}

\usepackage{xcolor}
\usepackage[normalem]{ulem}
\input{colordvi.tex}
\usepackage{graphicx}
\usepackage{float}
\usepackage{wrapfig}
\usepackage{bm}
\usepackage{amsmath,amssymb,amsfonts}
\usepackage{subfigure}
\usepackage{verbatim}
\usepackage{makeidx}
\definecolor{reviewgreen}{RGB}{0,105,45}

\usepackage{booktabs}
\usepackage{hyperref}
\usepackage{xcolor}
\usepackage{listings}
\usepackage{enumitem}
\usepackage{graphicx}
\usepackage{caption}
\usepackage{subcaption}
\usepackage{multirow}
\usepackage{array}
\usepackage{siunitx}

\usepackage[T1]{fontenc}

\subheader{APCTP Pre2026-018}

\title{
Benchmarking spherical neural networks for CMB non-Gaussianity
}

\author[a]{Suro Kim,}
\author[a,b]{Jinn-Ouk Gong,}
\author[c,d]{Sungwook E. Hong,}
\author[e]{and Chunglee Kim}
\affiliation[a]{Department of Science Education, Ewha Womans University, Seoul 03760, Korea}
\affiliation[b]{Asia Pacific Center for Theoretical Physics, Pohang 37673, Korea}
\affiliation[c]{Korea Astronomy and Space Science Institute, Daejeon 34055, Korea}
\affiliation[d]{Astronomy Campus, University of Science and Technology, Daejeon 34055, Korea}
\affiliation[e]{Department of Physics, Ewha Womans University, Seoul 03760, Korea}
\emailAdd{surokim@ewha.ac.kr}
\emailAdd{jgong@ewha.ac.kr}
\emailAdd{swhong@kasi.re.kr}
\emailAdd{chunglee.kim@ewha.ac.kr}

\abstract{We investigate the estimation of local-type primordial non-Gaussianity from simulated cosmic microwave background temperature maps pixelized using HEALPix using three neural network architectures designed for spherical data: a pixel-based HEALPix CNN, DeepSphere, and a HEALPix graph transformer. The simulated maps have a HEALPix resolution of $N_{\rm side}=64$ and a harmonic band limit of $\ell_{\rm max}=191$. We benchmark their performance against the Komatsu-Spergel-Wandelt (KSW) bispectrum estimator under four observational conditions: clean, noisy, masked, and combined noisy-and-masked skies. At $f_{\rm NL}=0$, the KSW estimator approaches the Cram\'er-Rao bound on the full sky and outperforms all three neural networks under all four observational conditions. However, at larger non-Gaussianity amplitudes, the best-performing neural network achieves a lower root-mean-square error than KSW across all four conditions, consistent with the limitations of the weak-non-Gaussianity approximation underlying the KSW estimator. This improvement occurs predominantly at amplitudes well beyond current observational constraints and does not imply improved sensitivity near the Gaussian limit. We further demonstrate that averaging predictions from five independently trained networks consistently improves the full-range estimation accuracy of all three neural architectures.}

\begin{document} 
\maketitle
\flushbottom

\section{Introduction}
\label{sec:intro}
Precision measurements of the cosmic microwave background (CMB) have demonstrated that the two-point statistics of the primordial curvature perturbation are well described by the $\Lambda$CDM model with inflationary initial conditions. These observations have provided strong support for the $\Lambda$CDM framework and for inflationary initial conditions. However, the detailed physics of inflation remains poorly understood, and higher-order statistics characterizing non-Gaussianities can provide additional information about the underlying inflationary dynamics. Canonical single-field slow-roll inflation models predict an unobservably small local-type non-Gaussianity~\cite{Maldacena:2002vr,Creminelli:2004yq}. Beyond this minimal scenario, multi-field inflation~\cite{Lyth:2002my,Lyth:2005fi} and non-canonical kinetic terms~\cite{Alishahiha:2004eh,Chen:2006nt} can generate local- and equilateral-type non-Gaussianity, respectively, with amplitudes orders of magnitude larger. Within the effective field theory of inflation, a broader range of interactions can generate additional bispectrum shapes, including the orthogonal type~\cite{Cheung:2007st,Senatore:2009gt}. Primordial non-Gaussianity at the three-point level is conventionally parameterized by the amplitude $f_{\rm NL}$ of a given bispectrum shape~\cite{Komatsu:2001rj}. Constraints on primordial non-Gaussianity therefore provide an important means of distinguishing between inflationary mechanisms, motivating the development and systematic assessment of methods for extracting $f_{\rm NL}$ from cosmological observations.

\medskip
The Komatsu--Spergel--Wandelt (KSW) estimator provides a computationally efficient estimate of $f_{\rm NL}$ for local-type bispectrum templates~\cite{Komatsu:2003iq}. While the estimator is optimal~\cite{Babich:2005en} in the weakly non-Gaussian regime under idealized observing conditions, realistic observations involve instrumental noise and Galactic masking. An isotropic noise spectrum, even if multipole-dependent, can be incorporated into the inverse-covariance weighting in harmonic space. A sky mask, by contrast, couples spherical-harmonic modes and makes the covariance non-diagonal. Practical cut-sky analyses therefore require additional treatment of these effects, including a linear correction evaluated using Monte Carlo (MC) simulations~\cite{Creminelli:2005hu,Yadav:2007ny}. The statistical efficiency and computational cost of practical cut-sky estimators therefore depend on how these covariance effects are treated~\cite{smith2009optimal,Smith:2006ud}.

\medskip
Machine learning offers an alternative approach to estimating primordial non-Gaussianity directly from CMB maps. Unlike conventional bispectrum estimators, neural networks can learn relevant features from simulated data without explicitly constructing a prescribed set of correlation functions. Nevertheless, applications of machine learning to CMB non-Gaussianity estimation have remained relatively limited. One important reason is that, in the weakly non-Gaussian regime of greatest observational interest, KSW estimators already extract nearly all the available Fisher information, leaving little room for improvement under ideal conditions. Earlier machine-learning approaches therefore often relied on precomputed summary statistics, such as wavelet moments or Minkowski functionals, rather than learning directly from CMB maps~\cite{Casaponsa:2013mja,Novaes:2014ska}. More recent studies have explored direct map-based regression using convolutional neural networks~\cite{Nagarajappa:2024nom,Melsen:2024eiw}

\medskip
Despite these challenges, learning directly from CMB maps provides a complementary approach to conventional estimators, particularly when observational effects complicate the treatment of the data covariance. Networks trained on appropriately simulated skies may learn to accommodate noise and masking without requiring explicit inverse-covariance filtering or linear corrections at inference time. Moreover, sufficiently flexible architectures may capture information beyond the leading-order bispectrum approximation when non-Gaussianity is appreciable. These possibilities motivate a systematic investigation of how accurately geometry-aware neural networks can recover local-type $f_{\rm NL}$, how robustly they perform under different observing conditions, and how their performance compares with that of a conventional bispectrum estimator applied to the same maps.

\medskip
For local-type non-Gaussianity, the importance of squeezed configurations makes the extraction and combination of information across different angular scales particularly relevant, providing further motivation to compare architectures with different mechanisms for aggregating spatial information. We estimate the amplitude of local-type primordial non-Gaussianity using neural-network architectures that operate directly on HEALPix-pixelized CMB maps~\cite{Gorski:2004by,Zonca:2019vzt}. Standard 2D convolutional neural networks (CNNs) require the spherical map to be flattened or projected onto one or more planar grids~\cite{Nagarajappa:2024nom}, introducing artificial neighborhood relations, projection distortions, and a loss of global rotational equivariance. Instead of imposing such a Euclidean representation, we use architectures that incorporate the geometry of the pixelized sphere directly into their operations. We consider three such models:
\begin{enumerate}
\item A pixel-based HEALPix CNN (HCNN): convolutions over local HEALPix neighborhoods~\cite{krachmalnicoff2019convolutional}

\item DeepSphere (DS): spectral graph convolutions on a graph representing the spherical data~\cite{defferrard2019deepsphere}

\item A HEALPix graph transformer (GT): graph-based attention~\cite{2017arXiv170603762V,dwivedi2020generalization,shi2020masked,bonev2026attention} with connectivity determined by the spherical pixel geometry

\end{enumerate}
The three architectures are described in Sec.~\ref{sec:models}.

\medskip
Our analysis focuses on three complementary aspects of neural-network-based $f_{\rm NL}$ estimation. First, we establish a direct and controlled comparison with the KSW bispectrum estimator by applying both conventional and learned estimators to the same simulated CMB realizations, including instrumental noise and Galactic masking. In particular, we implement the KSW estimator on the masked maps themselves, incorporating the corresponding Monte Carlo corrections rather than relying solely on idealized Fisher forecasts. Second, we investigate how the treatment of spherical geometry and spatial information affects the ability of neural networks to extract non-Gaussian signals. To this end, we compare pixel-based convolutional, graph convolutional, and graph attention-based architectures and examine the role of attention mechanisms and positional encodings. Third, we assess the statistical robustness of neural-network predictions across independent training runs and investigate whether ensemble averaging can improve their accuracy. Together, these tests provide a systematic benchmark of both the potential and the limitations of neural-network estimators for primordial non-Gaussianity. Related studies of spherical CNNs~\cite{Melsen:2024eiw} provide a useful point of comparison.

\medskip
We compare the three neural architectures with the KSW estimator using simulated CMB maps, with instrumental noise and Galactic masking introduced separately and in combination. At $f_{\rm NL}=0$, KSW outperforms all three networks, approaching the Cram\'er-Rao bound on the full sky. However, over the broad sampling range $|f_{\rm NL}|\leq1000$, the best-performing network achieves a lower root-mean-square error (RMSE) than KSW across all four observational conditions by factors of approximately $1.5$--$1.7$ (Sec.~\ref{sec:results-ksw}). We further find that differences in performance across network architectures are greater than those across positional encodings (Sec.~\ref{sec:pe-ablation}), and that ensemble averaging consistently improves full-range estimation accuracy (Sec.~\ref{sec:ensemble-explained}).

\medskip
This paper is organized as follows. Sec.~\ref{sec:data} describes the simulations, map construction and observing conditions. Sec.~\ref{sec:models} presents the KSW baseline and the three neural architectures. Sec.~\ref{sec:results} first defines the evaluation protocol, then compares performance against KSW (Sec.~\ref{sec:results-ksw}), training variability and ensembling (Sec.~\ref{sec:ensemble-explained}), attention and positional encoding (Sec.~\ref{sec:architecture-ablations}), and accuracy--cost trade-offs (Sec.~\ref{sec:param-matching}). Sec.~\ref{sec:summary} summarizes the findings and remaining limitations. Statistical details and additional controls are collected in the appendices.

\section{Simulations and data}
\label{sec:data}

All datasets used here are built in three stages: harmonic realizations of a non-Gaussian sky~\cite{elsner2009improved}, synthesis onto a HEALPix grid with rotational augmentation~\cite{Gorski:2004by,Zonca:2019vzt}, and the application of instrumental noise~\cite{Barron:2017kuo} and a Galactic mask~\cite{Planck:2015bpv}. The four observing conditions compared throughout --- clean, $+$ noise, $+$ masking, and $+$ noise, masking --- differ only in the last stage.

\subsection{Non-Gaussian realizations}
\label{sec:data-sims}

Local-type primordial non-Gaussianity is defined by a quadratic correction to
the Bardeen potential,
\begin{align}
  \Phi(\mathbf{x}) = \Phi_{\rm L}(\mathbf{x})
    + f_{\rm NL}\left[\Phi_{\rm L}^2(\mathbf{x})
    - \langle \Phi_{\rm L}^2 \rangle\right]\,,
  \label{eq:local}
\end{align}
with $\Phi_{\rm L}$ Gaussian. Because Eq.~\eqref{eq:local} is linear in $f_{\rm NL}$ and the radiation transfer is linear, the CMB temperature harmonic coefficients decompose exactly as
\begin{align}
  a_{\ell m}(f_{\rm NL}) = a^{\rm L}_{\ell m}
    + f_{\rm NL}\, a^{\rm NL}_{\ell m}\,,
  \label{eq:decomp}
\end{align}
where a realization of $\Phi_{\rm L}$ determines both $a^{\rm L}_{\ell m}$ and $a^{\rm NL}_{\ell m}$, defining a one-parameter family of skies indexed by $f_{\rm NL}$.

\begin{table}[bt]
\centering
\begin{tabular}{ccccccc}
\multicolumn{7}{c}{\sc Cosmology} \\
\toprule
$h$ & $\Omega_b h^2$ & $\Omega_c h^2$ & $\tau$ & $A_s$ & $n_s$ & $k_{\rm pivot}$ \\
\midrule
0.675 & 0.022 & 0.122 & 0.06 & $2.1 \times 10^{-9}$ & 0.965 & $0.05 {\rm Mpc}^{-1}$ \\
\bottomrule \\
\end{tabular}

\begin{tabular}{ccc}
\multicolumn{3}{c}{\sc Harmonic Realization} \\
\toprule 
$\ell_{\rm max}$ & $N_{\rm side}$ (Generation) & \# Realizations \\
\midrule
512 & 512 & 1000 \\
\bottomrule \\
\end{tabular}

\begin{tabular}{ccccccc}
\multicolumn{6}{c}{\sc Radial Block} \\
\toprule
\# Retained & $r_{\rm min}$ & $r_{\rm max}$ & Candidate & $\ell_{\rm max}$ & Transfer \\
Shells & [Mpc] & [Mpc] & Grid & (Shell Selection) & Weighting\\
\midrule
70 & 50 & 13885 & 1200 & 2700 & $T_\ell$ \\
\bottomrule \\
\end{tabular}

\begin{tabular}{ccc}
\multicolumn{3}{c}{\sc Numerics} \\
\toprule
$k\eta$ Factor & Covariance Truncation & Wiener Weights \\
\midrule
30 & $3 \times 10^{-5}$ & Enabled \\
\bottomrule
\end{tabular}
\caption{Configuration used to generate the non-Gaussian harmonic realizations.} 
\label{tab:almconfig}
\end{table}

\medskip
We generate the two components following Elsner \& Wandelt~\cite{elsner2009improved}. CAMB supplies the radiation transfer functions and the primordial power spectrum for a Planck-like cosmology ($H_0 = 67.5\,{\rm km\,s^{-1}Mpc^{-1}}$, $\Omega_b h^2 = 0.022$, $\Omega_c h^2 = 0.122$, $n_s = 0.965$, $A_s = 2.1\times10^{-9}$)~\cite{Planck:2018vyg}. The line of sight is discretized into 70 radial shells selected from a uniform candidate grid of $1200$ points spanning $50 \le r \le 13885\,$Mpc, so the finest spacing available is $11.5\,$Mpc. Radial discretization is the accuracy-critical step, and the shells are selected greedily from a fine candidate grid so that the recovered angular power spectrum matches the CAMB prediction (see Table~\ref{tab:almconfig}). The Gaussian potential is drawn shell by shell and integrated against the transfer function to give $a^{\rm L}$, while squaring the potential in real space on each shell and integrating the same way gives $a^{\rm NL}$. We generate 1000 independent realizations.

\subsection{Map construction and augmentation}
\label{sec:data-maps}

Maps are synthesized at $N_{\rm side}=64$, band-limited at $\ell_{\rm max} = 3N_{\rm side}-1 = 191$. This resolution keeps training tractable across the several architectures, encodings and repeated training runs compared in this work, at the cost of the small-scale information a higher-resolution analysis would retain.

\subsubsection{Decomposed storage}
Rather than fixing an $f_{\rm NL}$ per map and storing a single realized sky, we store the two components of Eq.~\eqref{eq:decomp} as separate channels in each map file, $m_{\rm L}$ and $m_{\rm NL}$, which are the pixel-space Gaussian and non-Gaussian components, respectively, generated by inverse harmonic transformation of $a^{\rm L}_{\ell m}$ and $a^{\rm NL}_{\ell m}$.
We sample $f_{\rm NL}$ as
\begin{align}
f_{\rm NL}^\text{train} \sim \text{Uniform}(-f_\text{max},f_\text{max}) \, ,
\end{align}
with $f_\text{max} = 1000$. Here, $\text{Uniform}(a,b)$ denotes a uniform probability distribution over the interval $[a,b]$. This distribution specifies the training range of $f_{\rm NL}$, rather than an observational prior on its physical value. Storing the Gaussian and non-Gaussian components separately allows us to generate maps with different $f_{\rm NL}$ values from the same underlying realization without additional harmonic simulations. A new amplitude is sampled during training, providing a range of training targets from a fixed set of independent skies. The same decomposition also enables paired comparisons at different $f_{\rm NL}$ values, reducing the effects of sample variance associated with the shared Gaussian realization.

\medskip
The Planck 2018 temperature-polarization bispectrum measurement gives $f_{\rm NL}^{\rm local}=-0.9\pm5.1$ (68\% CL)~\cite{Planck:2019kim}, while recent large-scale structure analyses provide independent constraints, such as $f_{\rm NL}^{\rm local}=-3.6^{+9.0}_{-9.1}$ (68\% CL) from DESI DR1 galaxy and quasar clustering~\cite{Chaussidon:2024qni}. Our sampling range $|f_{\rm NL}|\leq1000$ thus is roughly two orders of magnitude larger than the current observational uncertainties. Our broad training range is a practical choice intended to make the non-Gaussian signal sufficiently distinguishable during network training at the adopted angular resolution. It is not intended to represent the observationally favored range of $f_{\rm NL}$. Consequently, we evaluate the estimators both at $f_{\rm NL}=0$, where current observations are most relevant, and over the full training range, where differences in their response to appreciable non-Gaussianity become more apparent.

\subsubsection{Rotational augmentation}
Each map is augmented by a random rotation applied in harmonic space before synthesis, which is what allows several thousand training maps to be drawn from the 1000 independent seeds. With probability $0.9$ a rotation is applied; of those, a fraction $0.15$ are full $SO(3)$ rotations drawn from the Haar measure and the remainder are cheaper azimuthal rotations about the $z$ axis. Both components are rotated with the same sampled rotation, so Eq.~\eqref{eq:decomp} continues to hold. Two consequences follow: maps built from the same seed are not statistically independent, which is why the splits of Sec.~\ref{sec:data-splits} are defined over seeds rather than maps; and while rotation is a symmetry of the unmasked sky it is not one of a masked sky, since a Galactic mask is fixed in place and each realization therefore presents a different region to the cut.

\subsection{Observational conditions}
\label{sec:data-conditions}

Where noise is included,  
a realization of a Gaussian random field is drawn with the angular power spectrum
\begin{align}
  C_\ell^{\rm noise} =
  \frac{N_{\rm inst}^2 \left[1 + \left(\ell_{\rm knee}/\ell\right)^{\alpha}\right]}
       {B_\ell^2}\,,
  \qquad
  B_\ell = \exp\left[-\tfrac{1}{2}\ell(\ell+1)\sigma_b^2\right]\,.
  \label{eq:noise}
\end{align}
This spectrum combines white instrumental noise with a red ($1/f$-like) component to mimic the excess noise on large angular scales in CMB observations~\cite{Barron:2017kuo}. Here, $N_{\rm inst}$ denotes the white-noise level, $\ell_{\rm knee}$ is the multipole at which the red and white components are equal, and $\alpha$ controls the low-multipole scaling. The Gaussian beam transfer function is $B_\ell=\exp[-\ell(\ell+1)\sigma_b^2/2]$, with $\sigma_b=\mathrm{FWHM}/\sqrt{8\ln2}$.

\medskip
At the relatively low angular resolution considered here, our primary goal is not to reproduce the sensitivity of a particular CMB experiment, but to construct a controlled test of estimator performance under appreciable instrumental contamination. We therefore adopt a deliberately elevated noise level, $N_{\rm inst}=282.8\,\mu$K\,arcmin, together with $\ell_{\rm knee}=100$ and $\alpha=3$, following the noise parameters of Melsen, Fl\"{o}ss \& Meerburg~\cite{Melsen:2024eiw}. The enhanced low-multipole noise is particularly relevant for local-type non-Gaussianity, whose signal is sensitive to couplings between long- and short-wavelength modes. The elevated white-noise level ensures a measurable degradation of estimator performance at our adopted resolution. These noise parameters are intended to provide a controlled stress test, rather than as a forecast for any specific observational survey. A noise realization n is added to the Gaussian channel $m_{\rm L}$ alone, so that the observed map is $m_{\rm L} + n + f_{\rm NL}\,m_{\rm NL}$.

\begin{figure}[bt]
\centering
\includegraphics[width=\textwidth]{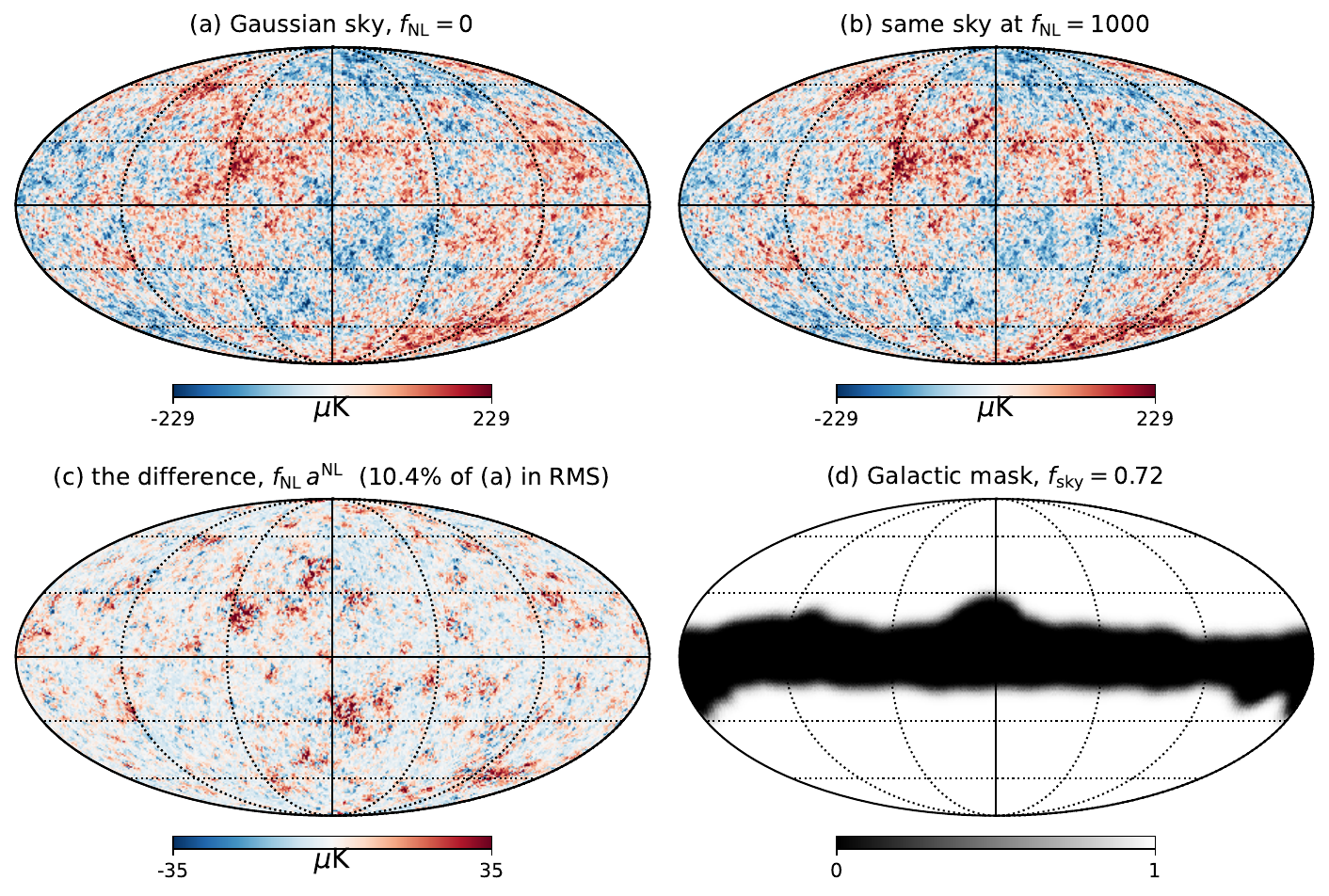}
\caption{Sky maps corresponding to one test realization of $\left\{ a^{\rm L}, a^{\rm NL} \right\}$. Panels (a) and (b) are $\Delta T$ maps at $f_{\rm NL} = 0$ and $1000$, respectively. Panel (c) is the difference between them, $f_{\rm NL}\,m_{\rm NL}$. Panel (d) is the apodized Galactic mask used in the two masked conditions.}
\label{fig:example_maps}
\end{figure}

\medskip
For the masked conditions we use the Planck High Frequency Instrument (HFI) Galactic-plane mask, which is built from 353 GHz emission and distributed in apodized form; we take the variant retaining $80\%$ of the sky~\cite{Planck:2015bpv}.
We downgrade it to $N_{\rm side}=64$ by averaging, and we keep the apodization rather than thresholding it, so the working mask is a smooth weight $w \in [0,1]$: $19.9\%$ of pixels are fully cut, $50.1\%$ fully retained, and the remaining $30.0\%$ lie in the apodized transition. Because the taper reduces the weight of that transition region, the mean weight falls below the nominal sky coverage, $f_{\rm sky} \equiv \langle w \rangle = 0.72$. The mask is applied multiplicatively to both channels after noise has been added. Figure~\ref{fig:example_maps} shows one test realization under these conditions, together with the component the methods must measure and the mask itself.

\subsection{Splits and dataset variants}
\label{sec:data-splits}

Because augmented maps from a common seed share their underlying sky, the train/validation/test division is made over seeds, not maps: the 1000 seeds are partitioned once into $600$ train, $100$ validation and $300$ test, and every map in a split is drawn from that split's seeds only (Table~\ref{tab:splits}). No sky realization is therefore shared between training and testing, in any rotation. The Gaussian-only evaluation set is built from the test seeds and evaluated at $f_{\rm NL}=0$; it measures the estimation error of a method in the absence of primordial non-Gaussianity.

\begin{table}[bt]
\centering
\begin{tabular}{lrr}
\toprule
Split & Seeds & Maps \\
\midrule
train           & 600 & 3000 \\
validation      & 100 & 500 \\
test            & 300 & 1500 \\
\bottomrule
\end{tabular}
\caption{Split sizes. Maps are sampled from the seeds of their split, with rotations sampled independently according to the augmentation procedure described in Sec.~\ref{sec:data-maps}}.
\label{tab:splits}
\end{table}

\medskip
Because maps generated from the same seed share their underlying CMB realization, their estimation errors are generally correlated. We quantify this dependence using the Pearson correlation coefficient $r$ between the errors of different augmented maps originating from the same seed, evaluated at $f_{\rm NL}=0$. The correlation is approximately $r=0.98$ on the full sky and decreases to $r=0.69$–$0.89$ under masking, where different rotations expose different portions of the underlying sky. Consequently, confidence intervals for sky-sampling uncertainty are constructed by resampling independent seeds rather than individual maps.

The four conditions (Table~\ref{tab:conditions}) share the same seeds, split assignment and rotation stream, and differ only in the observational effects applied. Corresponding maps across datasets are exactly related --- 
for a fixed noise realization, the masked map is obtained by multiplying its unmasked counterpart by the mask
--- so degradation from one condition to the next is measured on identical skies.

\begin{table}[bt]
\centering
\begin{tabular}{lccc}
\toprule
Condition & Noise & Mask & $f_{\rm sky}$ \\
\midrule
clean            & ---                  & ---                    & 1.00 \\
+ noise          & Eq.~\eqref{eq:noise} & ---                    & 1.00 \\
+ masking        & ---                  & Galactic, apodized & 0.72 \\
+ noise, masking & Eq.~\eqref{eq:noise} & Galactic, apodized & 0.72 \\
\bottomrule
\end{tabular}
\caption{Dataset variants. All share $N_{\rm side}=64$, $\ell_{\rm max}=191$, $f_{\rm NL}\sim\text{Uniform}(-1000,1000)$, and $\Delta T/T$ units.}
\label{tab:conditions}
\end{table}

\section{Models}
\label{sec:models}

This section describes the four methods we compare. We begin with the classical KSW estimator (Sec.~\ref{sec:ksw}), which is the baseline for the performance of the learned models, and then turn to the three networks. We first describe the structure shared by the three architectures (Sec.~\ref{sec:common}), followed by the specific features of each model.

\subsection{KSW estimator baseline}
\label{sec:ksw}

As a classical baseline we implement the cubic Komatsu--Spergel--Wandelt (KSW) estimator~\cite{Komatsu:2003iq}, which reconstructs $f_{\rm NL}$ from a weighted sum over triangle configurations of the observed bispectrum,
\begin{align}
  \hat{f}_{\rm NL} = \frac{S_{\rm cubic}[\bar a] - S_{\rm lin}[\bar a]}{F}\,,
\end{align}
where $\bar a = \mathbf{C}^{-1}a$ denotes the inverse-covariance-filtered spherical harmonic coefficients of the observed map. We use a diagonal approximation to the inverse covariance, $(\mathbf{C}^{-1})_{\ell m,\ell^\prime m^\prime}\approx\delta_{\ell\ell^\prime}\delta_{mm^\prime}/C_\ell^{\rm tot}$, rather than a full (e.g.\ Wiener) filter. $S_{\rm cubic}$ is the cubic (bispectrum) statistic built from the target shape's reduced bispectrum, $S_{\rm lin}$ is a linear correction term, and $F$ is the Fisher normalization:%
\begin{align}
  S_{\rm cubic}[\bar a] &= \frac{1}{6}\sum_{\ell_i m_i}
     \mathcal{G}^{m_1m_2m_3}_{\ell_1\ell_2\ell_3}\,
     b_{\ell_1\ell_2\ell_3}\,
     \bar a_{\ell_1 m_1}\bar a_{\ell_2 m_2}\bar a_{\ell_3 m_3}\,,
  \label{eq:scubic}
  \\
  S_{\rm lin}[\bar a] &= \frac{1}{2}\sum_{\ell_i m_i}
     \mathcal{G}^{m_1m_2m_3}_{\ell_1\ell_2\ell_3}\,
     b_{\ell_1\ell_2\ell_3}\,
     \left\langle \bar a_{\ell_1 m_1}\bar a_{\ell_2 m_2}\right\rangle_{\rm MC}
     \bar a_{\ell_3 m_3}\,,
  \label{eq:slin} \\
  F
    &= \frac{1}{6}\sum_{\ell_1\ell_2\ell_3}
      \frac{\left(B^{f_{\rm NL}=1}_{\ell_1\ell_2\ell_3}\right)^2}
           {C^{\rm tot}_{\ell_1}C^{\rm tot}_{\ell_2}C^{\rm tot}_{\ell_3}}\,,
  \label{eq:fisher}
\end{align}
where $b_{\ell_1\ell_2\ell_3}$ is the reduced bispectrum of the local shape at $f_{\rm NL}=1$ and $\mathcal{G}^{m_1m_2m_3}_{\ell_1\ell_2\ell_3}=\int\, d^2\hat{\mathbf{n}}\,Y_{\ell_1m_1}Y_{\ell_2m_2}Y_{\ell_3m_3}$ is the Gaunt integral, which enforces the triangle and parity conditions. 
The angular brackets in $S_{\rm lin}[\bar a]$ denote an average over the MC simulations described below.  
The expression for $F$ assumes a full sky with isotropic Gaussian covariance. Also, $B_{\ell_1\ell_2\ell_3}=h_{\ell_1\ell_2\ell_3}b_{\ell_1\ell_2\ell_3}$ denotes the angle-averaged bispectrum, with $h_{\ell_1\ell_2\ell_3}$ defined by
\begin{align}
h_{\ell_1\ell_2\ell_3} &= \sqrt{\frac{(2\ell_1+1)(2\ell_2+1)(2\ell_3+1)}{4\pi}}
\begin{pmatrix}\ell_1&\ell_2&\ell_3\\0&0&0\end{pmatrix},
\label{eq:gaunt-h}
\end{align}
where the parentheses denote the Wigner 3-j symbol. The linear correction accounts for anisotropic mode coupling induced by the sky mask and, more generally, anisotropic observational noise. Its primary role is to reduce the additional estimator variance associated with these departures from statistical isotropy, rather than to remove a bias in the mean of the cubic statistic.

\medskip
The linear correction
is evaluated using MC simulations processed consistently with the observed maps, while the normalization $F$ is taken from Eq.~\eqref{eq:fisher}, rescaled by $f_{\rm sky}$ where a mask is applied. In particular, under a sky mask, the simulations must undergo the same masking and filtering procedures as the data to capture the anisotropic covariance responsible for the additional estimator variance. 
Each condition uses $300$ Gaussian realizations, drawn from the model spectra independently of the test skies. Our masked-sky baseline therefore applies the same apodized mask used to build the input maps (Sec.~\ref{sec:data-conditions}) to each MC realization -- converting it to a map, multiplying by the mask, and transforming back to harmonic space -- before filtering and accumulating it into $S_{\rm lin}$.
More generally, the simulations are passed through the same pixelization as the data, mask or no mask, so that both carry identical processing. We also applied an affine calibration, $\hat f_{\rm NL}\to a\hat f_{\rm NL}+b$, to the raw statistic. The coefficients $a$ and $b$ were fitted using the 3000 training-split maps, which contain no sky realizations in common with the 1500 test-split maps. The fitted slopes are $0.999$, $0.999$, $1.068$, and $1.042$ for the four observing conditions, respectively. They are consistent with unity for the full-sky cases and deviate appreciably from unity only when a mask is applied, because the diagonal filter is not the exact inverse covariance on a cut sky (Appendix~\ref{app:ksw-checks}).

\medskip
The Cram\'er-Rao inequality states that any \textit{unbiased} estimator of $f_{\rm NL}$ has variance at least $F^{-1}$; we write $\sigma_F \equiv F^{-1/2}$ for that bound and use it in Sec.~\ref{sec:results-ksw} as the yardstick against which both the estimator and the networks are measured. Two caveats matter later. The bound constrains unbiased estimators only --- a regressor that trades a little bias for less variance may legitimately fall below it --- and the closed form in Eq.~\eqref{eq:fisher} assumes a full sky, so under a Galactic cut it is no longer the strict bound but only an approximation to it (Sec.~\ref{sec:results-ksw}).

\subsection{Structure common to the three networks}
\label{sec:common}

\begin{figure}[bt]
\centering
\includegraphics[width=\textwidth]{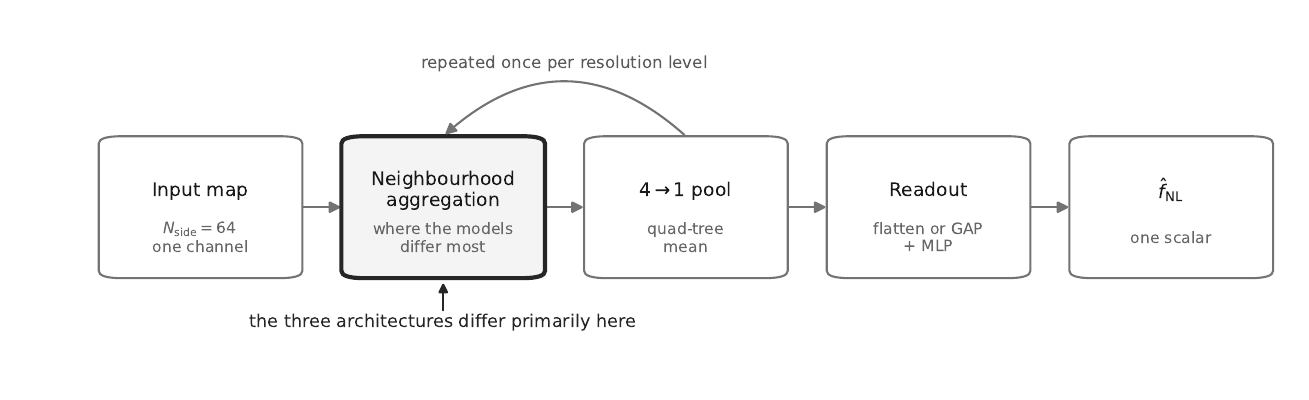}
\caption{The pipeline the three networks share. A map enters at $N_{\rm side}=64$ with one channel; a neighbourhood of each pixel is combined into a new value for that pixel; the four children of every HEALPix parent are averaged, halving $N_{\rm side}$; and the two steps repeat, once per resolution level, until a readout reduces what is left to the single number $\hat{f}_{\rm NL}$. The shaded stage is where the three models differ most, and Figure~\ref{fig:architectures} shows how.
}
\label{fig:common}
\end{figure}

All three networks take the same input --- a single-channel $N_{\rm side}=64$ HEALPix temperature map, normalized per map --- and return a single scalar, the estimate of $f_{\rm NL}$. They share three stages, drawn in Figure~\ref{fig:common}.

\begin{figure}[bt]
\centering
\includegraphics[width=\textwidth]{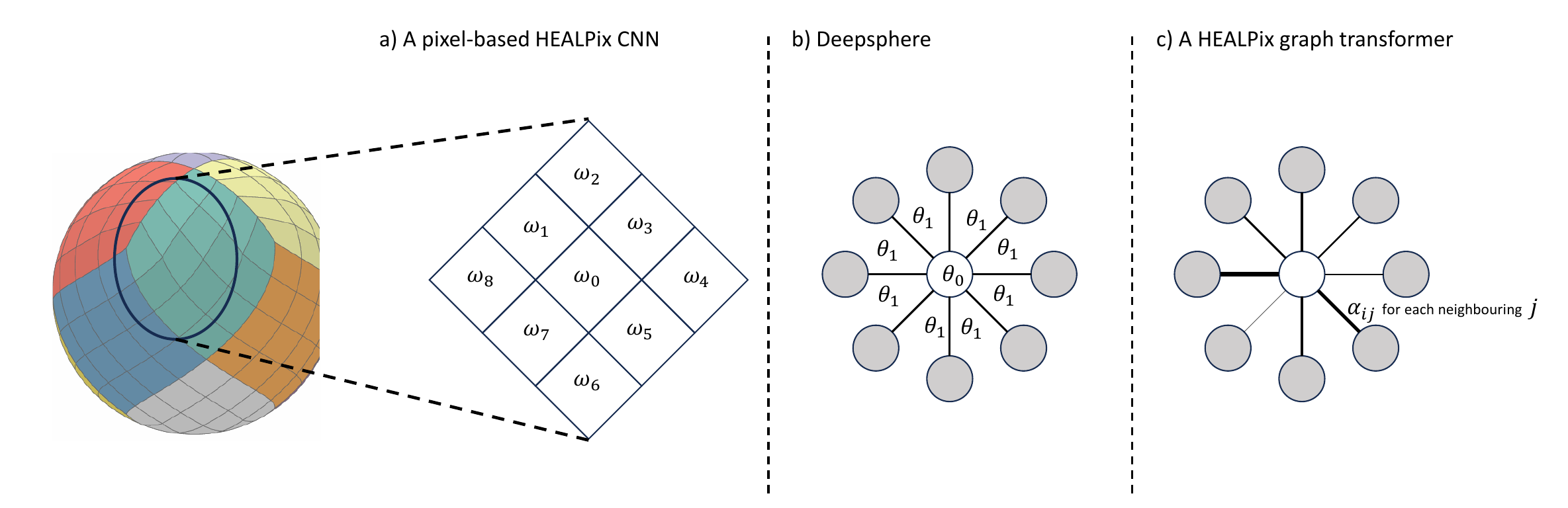}
\caption{Difference in how
HEALPix neighbourhoods of a given pixel is combined into that pixel's new value for each architecture:
(a)~HCNN reads the neighbourhood as a fixed nine-element stencil and gives each slot its own free weight $\omega_0,\ldots,\omega_8$; nothing ties the weights to one another, so the rule is tied to the numbering of the slots. 
(b)~DS applies a polynomial in the graph Laplacian. At the order $K=2$ used here this is $\theta_0 \mathbf{I} + \theta_1 \tilde{\mathbf{L}}$, which reaches the same nine pixels through a \textit{single} free coefficient $\theta_1$ for the whole neighbourhood. 
(c)~GT uses both  the geodesic distance and heat-kernel value from (b) as edge features. The attention weight $\alpha_{ij}$ (edge thickness) is computed from the features of the two pixels and their connecting edge using learnable projections shared across all edges. Unlike the slot-dependent weights in (a) and the separation-dependent filtering in (b), the attention weights in (c) depend on the input features and are recomputed for each input map.}
\label{fig:architectures}
\end{figure}

\begin{itemize}
\item{Neighbourhood aggregation:} Each network repeatedly replaces the value at a pixel by a learned combination of the values in a neighbourhood of that pixel. This is the primary stage in which the three genuinely differ, and Figure~\ref{fig:architectures} shows the three rules side by side; the subsections that follow define them.
\item{Hierarchical pooling:} This is the step which corresponds to $2\times2$ average pooling on a regular image grid. Four child HEALPix pixels at resolution $N_{\rm side}$ always share one parent at $N_{\rm side}/2$. After each stage of aggregation the four children are averaged into their parent, halving $N_{\rm side}$ and reducing the pixel count by a factor of four.
\item{Readout:} After the last pooling stage the remaining pixel features are reduced to a vector --- either by flattening them or by a global average pool (GAP) over the pixels --- and passed through a small multi-layer perceptron that outputs the scalar prediction. Where the features are flattened, a dropout layer precedes the perceptron,  with rate $0.2$ for HCNN and $0.3$ for DS.
\end{itemize}

Every configuration reported in Sec.~\ref{sec:results} is trained five times from independent random initializations and independent shuffling of the training stream, differing only in the random seed. We report both the spread across those runs and the ensemble formed by averaging their predictions~\cite{NIPS1994_b8c37e33} (Sec.~\ref{sec:howwecompare}). Unless stated otherwise, a quoted RMSE is the ensemble value. Table~\ref{tab:architectures} summarizes the three architectures, which are described in detail in the following subsections.

\subsection{Pixel-based HEALPix CNN (HCNN)}
\label{sec:pixelcnn}
HCNN follows the design introduced by Krachmalnicoff \& Tomasi (2019)~\cite{krachmalnicoff2019convolutional}, which adapts ordinary 2-dimensional convolutional network operations to the HEALPix pixelization by exploiting its fixed, nearly-uniform 8-neighbor connectivity, and which we extend here with an optional self-attention stage. 

\begin{table}[bt]
\centering
\small
\begin{tabular}{lccc}
\toprule
 & HCNN & DS & GT \\
\midrule
Neighbourhood     & HEALPix $8$-neighbour & Graph, $k=8$        & $k$-NN, $k=8$ \\
Aggregation       & $9$-tap shared weights & Chebyshev, $K=2$   & Multi-head graph attention \\
Edge features     & ---                   & Heat-kernel weights & Geodesic distance $+$ Heat kernel \\
Resolution levels & $6$                   & $7$                 & $3$ \\
Channels          & $12$--$32$            & $32$--$128$         & $16$ \\
Pooling           & $4\to1$ mean     & $4\to1$ mean   & $4\to1$ mean \\
Attention at      & $N_{\rm side}=16, 8$  & $N_{\rm side}=16, 8$ & every level \\
Readout           & Flatten $+$ MLP       & Flatten $+$ MLP     & GAP $+$ MLP \\
\bottomrule
\end{tabular}
\caption{The three architectures as trained.
}
\label{tab:architectures}
\end{table}

\subsubsection{Neighbor convolution}

For each HEALPix pixel $i$, we look up its (up to) 8 neighboring pixels. In a HEALPix grid, 24 pixels have only seven true neighbours rather than eight. For these we substitute a zero-valued dummy neighbour so that every pixel has a fixed-size neighbourhood of 9 (itself plus 8 neighbours). Stacking the neighbour values then turns the spherical convolution into an ordinary 1-dimensional convolution
\begin{align}
  h^{\rm cnn}_i = \mathbf{W}^{\rm cnn} \, [x_{n_1},\, x_{n_2},\, \ldots,\, x_i,\, \ldots,\, x_{n_8}]^\top + b,
  \quad n_k \in \mathcal{N}(i)\,,
\end{align}
where $\mathcal{N}(i)$ denotes the set of pixels neighbouring pixel $i$. The eight neighbours are listed in the fixed order returned by the HEALPix neighbour table (SW, W, NW, N, NE, E, SE, S), and slot $k$ of the weight vector always multiplies the same compass direction, so the operation is \textit{not} invariant under permuting $\{n_k\}$. This is precisely what distinguishes panel~(a) of Figure~\ref{fig:architectures} from the other two: the rule is indexed by slot, and a rotation of the sky that reshuffles which neighbour lands in which slot changes the output. The same weights $\mathbf{W}^{\rm cnn}$ are applied at every pixel, so the layer is equivariant under the discrete rotations of the HEALPix grid that map the neighbour ordering onto itself, but not under a general rotation.

\subsubsection{Self-attention block}

After several rounds of convolution and pooling we optionally insert a pre-layer-norm multi-head self-attention block, which lets every pixel attend to every other pixel at a given resolution rather than only its local 8-neighbor patch:
\begin{align}
\text{Attn}(Q,\; K,\; V) = \mathrm{softmax}\!\left(\frac{QK^\top}{\sqrt{d_k}}\right) V \,.
\end{align}
Here $Q$, $K$, and $V$ denote the query, key, and value matrices, respectively, obtained by learned linear projections of the layer-normalized per-pixel features $\mathbf{X}$:
\begin{align}
Q=\mathbf{X}\mathbf{W}_Q\,,\qquad
K=\mathbf{X}\mathbf{W}_K\,,\qquad
V=\mathbf{X}\mathbf{W}_V\,.
\end{align}
The product $QK^\top$ determines the pairwise attention scores between pixels, and $d_k$ denotes the key dimension per attention head. The block first layer-normalizes the incoming feature map, computes multi-head attention, and adds the result back through a residual connection; a second residual sub-block applies a two-layer feed-forward network with a $4\times$ channel expansion, a rectified linear unit (ReLU) nonlinearity, and dropout at rate $0.1$. We consider two approaches to incorporating geometric information into the attention mechanism.

\subsubsection{Absolute positional encoding}

One choice of encoding $\mathbf{P}$ represents each pixel by its Cartesian position $\mathbf{n}_i = (x_i, y_i, z_i)$ on the unit sphere, expanded
in a bank of Fourier features:
\begin{align}
\mathbf{f}_i = \bigl[\sin(k x_i),\, \cos(k x_i),\,\sin(k y_i),\, \cos(k y_i),\,\sin(k z_i),\, \cos(k z_i)\bigr]_{k=1}^{K_{\rm freqs}}
\in \mathbb{R}^{6K_{\rm freqs}}\,,
\end{align}
where $K_{\rm freqs}$ denotes the number of Fourier frequencies used for each Cartesian coordinate, giving a positional feature vector of dimension $6K_{\rm freqs}$.
\footnote{The three components are indeed not independent: $x_i^2+y_i^2+z_i^2=1$, so the encoding is a redundant parameterization of a two-dimensional surface. This is harmless but not free. The constraint means the $6K_{\rm freqs}$ features span a lower-dimensional manifold rather than filling $\mathbb{R}^{6K_{\rm freqs}}$, so some of the capacity of the projection that follows is spent representing the sphere itself. It does not introduce any ambiguity --- the map from $\mathbf{n}_i$ to $\mathbf{f}_i$ is injective --- and the subsequent learned projection is free to undo the redundancy.}%
We use $K_{\rm freqs}=4$ throughout as a fixed hyperparameter, without further optimization. The ablation study in Sec.~\ref{sec:pe-ablation} compares this encoding with the geodesic spatial bias at the same network configuration.

\medskip
The Fourier features $\mathbf{f}_i$ are projected onto the attention channel dimension by a two-layer multi-layer perceptron (MLP), defining the positional encoding $\mathbf{P}_i$ as 
\begin{align}
  \mathbf{P}_i = \alpha \cdot \mathrm{MLP}(\mathbf{f}_i) \in \mathbb{R}^C \,.
\end{align}
Here, $C$ is the channel width of the feature map at the resolution where the attention block sits, so that $\mathbf{P}_i$ can be added to the query and key vectors of that block. The learnable scalar $\alpha$ controls the contribution of the positional encoding to the attention mechanism. We initialize $\alpha=0$ so that attention initially depends only on the pixel features.

\medskip
The positional encoding is added to the layer-normalized features $\mathbf{X}$ before the query and key projections but not before the value projection:
\begin{align}
\text{Attn}\left((\mathbf{X}+\mathbf{P})\mathbf{W}_Q,\,
(\mathbf{X}+\mathbf{P})\mathbf{W}_K,\,
\mathbf{X}\mathbf{W}_V\right)\,.
\label{eq:attn-pe}
\end{align}
The encoding thus directly affects the attention weights but not the value vectors. Since the encoding is constructed from Cartesian coordinates in a fixed reference frame, it introduces absolute positional information and does not preserve rotational equivariance by construction. Its impact on rotational consistency is investigated in Sec.~\ref{sec:pe-ablation}.

\subsubsection{Geodesic spatial attention bias}

As an alternative to encoding absolute position, we precompute the pairwise geodesic angular distance between every pair of pixels at the current resolution and sort each pair into one of $B$ distance bins. A learnable scalar bias is assigned to each distance bin, shared across attention heads, so that pixel pairs at similar angular separation share the same learned bias regardless of where they lie on the sphere. This makes the bias invariant to absolute sky position by construction.

\medskip
Unlike the positional encoding in Eq.~\eqref{eq:attn-pe}, the geodesic bias is added directly to the attention scores before the softmax operation:
\begin{align}
\text{Attn}(Q,K,V) = \mathrm{softmax}\!\left(\frac{QK^\top}{\sqrt{d_k}}+\bigl[\beta_{u(i,j)}\bigr]_{ij}\right)V\,,
\end{align}
where $u(i,j)\in\{1,\ldots,B\}$ denotes the distance bin corresponding to the pixel pair $(i,j)$, and $\beta_1,\ldots,\beta_B$ are the learnable bias parameters.

\medskip
The two approaches differ in how geometric information is incorporated into the attention mechanism. The XYZ Fourier encoding introduces absolute positional information through the query and key projections, whereas the geodesic bias depends only on the angular separation between pixels and is added directly to the attention scores. We compare these two approaches for both HCNN and DS in Sec.~\ref{sec:pe-ablation}.

\subsection{DeepSphere (DS)}
\label{sec:deepsphere}
DS~\cite{defferrard2019deepsphere} treats the HEALPix pixelization as a graph, with pixels as nodes and edges connecting angularly nearby pixels, and replaces ordinary convolutions with spectral graph convolutions defined on that graph.

\subsubsection{Chebyshev graph convolution}

Graph convolution on the HEALPix pixel graph is defined through the normalized graph Laplacian, $\mathbf{L} = \mathbf{I} - \mathbf{D}^{-1/2}\mathbf{A}\mathbf{D}^{-1/2}$, where $\mathbf{A}$ is the sparse pixel adjacency-weight matrix and $\mathbf{D}$ the corresponding degree matrix. A learnable filter is applied as a polynomial expansion with $K$ terms in the rescaled Laplacian,
\begin{align}
  \mathbf{h}^{\rm ds} = \sum_{k=0}^{K-1} \theta_k \, T_k(\tilde{\mathbf{L}}) \, \mathbf{x},
  \quad \tilde{\mathbf{L}} = \frac{2}{\lambda_{\max}}\mathbf{L} - \mathbf{I}\,,
\end{align}
where $\lambda_{\max}$ is the largest eigenvalue of $\mathbf{L}$. The rescaling by $2/\lambda_{\max}$ maps the spectrum of $\mathbf{L}$, which lies in $[0,\lambda_{\max}]$ with $\lambda_{\max}\le 2$ for a normalized Laplacian, onto $[-1,1]$, the interval on which the Chebyshev polynomials are bounded and orthogonal; without it the higher-order terms $T_k(\tilde{\mathbf{L}})$ would grow without bound and the expansion would be numerically unusable. We estimate $\lambda_{\max}$ for each graph by power iteration from a fixed starting vector, so that the same graph always yields the same operator and a trained model can be rebuilt exactly.

\medskip
The coefficients $\theta_k$ are trained jointly with the rest of the network and $T_k$ is the $k$-th Chebyshev polynomial,
\begin{align}
T_n(x)=2xT_{n-1}(x)-T_{n-2}(x)\,,\qquad T_0(x)=1\,,\qquad T_1(x)=x\,.
\end{align}
Because the Chebyshev polynomials are orthogonal,
\begin{align}
\int_{-1}^1 T_n(x)T_m(x)\frac{dx}{\sqrt{1-x^2}}=0\,, \qquad \text{when} \quad n\neq m\,,
\end{align}
and satisfy the reflection property $T_n(-x)=(-1)^nT_n(x)$, truncating the sum at order $K$ yields a filter whose response is supported within $K-1$ hops of each node in the graph. In other words, $K$ plays the role of the kernel size in an ordinary CNN, controlling the effective receptive field of the convolution, without requiring an explicit eigendecomposition of $\mathbf{L}$.

\subsubsection{Mid-level attention}

At a chosen intermediate resolution we insert a global self-attention block, of the same pre-layer-norm transformer form described in Sec.~\ref{sec:pixelcnn}, that lets every pixel attend to every other pixel at that resolution rather than only its graph neighbours. Two positional encodings are available at this stage, and they are the same two the pixel-based model uses (Sec.~\ref{sec:pixelcnn}): the gated XYZ Fourier encoding added to the queries and keys, and the geodesic spatial attention bias added to the attention scores. Using an identical pair for both architectures is what makes the ablation of Sec.~\ref{sec:pe-ablation} a comparison of encodings rather than of implementations.

\subsection{HEALPix graph transformer (GT)}
\label{sec:graphtransformer}

\subsubsection{Architecture}

Several approaches have been developed to incorporate spherical geometry into transformer architectures. HEAL-SWIN~\cite{carlsson2024heal} adapts the shifted-window mechanism to the nested structure of the HEALPix grid, and neighbourhood attention over geodesic disks has been formulated on equiangular grids~\cite{bonev2026attention}. In our implementation, motivated by the statistical isotropy of the underlying CMB signal, we encode the relative positions of pixels solely through their geodesic distance. The resulting attention bias is invariant under rotations, analogous to the radial dependence of the graph filters in DeepSphere~\cite{defferrard2019deepsphere}.

\medskip
GT treats the HEALPix map as a sparse graph and applies graph-attention message passing restricted to each pixel's $k$-nearest neighbours, following the graph transformer operator of Shi et al.~\cite{shi2020masked}:
\begin{align}
  \mathbf{h}^{\rm gt}_i = \sum_{j \in \mathcal{N}(i)} \alpha_{ij}
  \left(\mathbf{W}_V \mathbf{x}_j + \mathbf{W}_E \mathbf{e}_{ij}\right)\,,
\end{align}
where $\alpha_{ij}$ is a multi-head attention coefficient computed from the query/key projections of pixels $i$ and $j$, and $\mathbf{e}_{ij}$ is an edge feature encoding the geodesic distance between the two pixels together with a heat-kernel weight. $\mathbf{W}_V$ is the learned value projection of the attention block of Sec.~\ref{sec:pixelcnn}, applied here to the feature vector $\mathbf{x}_j$ of the neighbouring pixel, and $\mathbf{W}_E$ is a second learned projection that maps the edge feature into the same space, so that geometry enters the message additively alongside the neighbour's features. The heat-kernel weight is the edge weight $w_{ij} = \exp\!\left(-d_{ij}^2/4t\right)$, with $d_{ij}$ the geodesic distance between pixel centres and the width fixed at $t = \tfrac{1}{2}\,\mathrm{median}(d_{ij}^2)$ over the edges of that graph, so that it adapts to the resolution; it is the same weighting that defines the adjacency matrix $\mathbf{A}$ of Sec.~\ref{sec:deepsphere}, and it decays smoothly with separation rather than treating all $k$ neighbours alike. This allows the network to learn feature-dependent weights within a geometrically defined neighbourhood, rather than relying on fixed convolutional coefficients. Unlike HCNN and DS, which optionally introduce global self-attention after convolution and pooling, GT employs local graph attention as its primary mechanism for aggregating spatial information. Geometric information is incorporated directly into the messages exchanged between neighbouring pixels, rather than through a separate positional encoding or spatial bias in an auxiliary global-attention block.

\medskip
The network begins with a linear projection from the raw per-pixel input features to the hidden dimension,  followed by $L$ stacked graph-transformer layers. Each layer is wrapped in a residual connection with layer normalization and followed by a feed-forward sub-block consisting of two linear layers with a Gaussian error linear unit (GELU) nonlinearity and dropout in between. After the final layer, pixel features are aggregated by a global mean pool over the graph and mapped to the scalar $f_{\rm NL}$ prediction by a small output MLP.

\subsubsection{Hierarchical pooling variant}
\label{sec:graphtransformer-pyramid}

The flat architecture above applies every graph-transformer layer at the native map resolution, so attention is restricted to each pixel's immediate $k$-neighbourhood at every layer; longer-range interactions can only be captured by stacking more layers. We additionally implement a hierarchical variant that alternates graph-transformer stages with a resolution-halving pooling step, in the same spirit as the DS pyramid of Sec.~\ref{sec:deepsphere}. All GT results reported in Sec.~\ref{sec:results} use this hierarchical variant, with 3 stages ($N_{\rm side}=64\to32\to16$), one graph-transformer block per stage, hidden width 16, and $k=8$ nearest neighbours.

\section{Results}
\label{sec:results}

We compare the methods along three axes: precision near the Gaussian limit and across the training range, reproducibility across training runs, and the accuracy gained from architectural choices at a given computational cost. The four observing conditions share the underlying skies and differ only in the noise and masking applied (Table~\ref{tab:conditions}).

\subsection{Evaluation protocol}
\label{sec:howwecompare}

We evaluate each method on Gaussian-only maps ($f_{\rm NL}=0$) and on maps spanning $|f_{\rm NL}|\leq1000$. The former probes sensitivity near the observationally relevant regime. The latter measures performance over the broad distribution used for training, not an observational prior. Within each evaluation, the methods use the same $1500$ test maps derived from $300$ independent skies.

\medskip
Unless stated otherwise, an ML result is the RMSE of the mean prediction from five independently trained runs of a fixed configuration. This is distinct from the mean of five single-run RMSEs. We retain all five members, including poorly converged runs, rather than selecting them by test performance. The fiducial HCNN and DS configurations use attention with geodesic bias. The fiducial configurations provide a common starting point for evaluating the three architectures under identical observing conditions, rather than a comparison at fixed model capacity or computational cost. The dependence on architectural choices and computational resources is examined separately in Secs.~\ref{sec:architecture-ablations} and \ref{sec:param-matching}. GT uses the hierarchical configuration of Sec.~\ref{sec:graphtransformer-pyramid}. KSW is evaluated once per map with the baseline filtering and calibration of Sec.~\ref{sec:ksw}.

\medskip
We distinguish uncertainty due to the finite sample of test skies from variability across training runs. Unless otherwise specified, a quoted $95\%$ confidence interval is a paired cluster bootstrap interval over the $300$ independent skies~\cite{Efron:1986hys,10.1111/j.1467-9868.2007.00593.x,Davison_Hinkley_1997}, retaining all maps from a selected sky. For comparisons between methods, pairing means that both methods are evaluated on the same resampled skies in each bootstrap replicate. These intervals quantify sky-sampling uncertainty for the fitted ensembles and exclude training-run variability. Single-run standard errors and delete-one-run diagnostics describe training variability separately. Further, to assess the sensitivity of ensemble comparisons to training variability, we additionally perform two-sided permutation tests over the independently trained runs~\cite{10.1214/088342304000000396}. The resulting $p$-values are interpreted as exploratory diagnostics of configuration-dependent differences, without correction for multiple comparisons. Details of the statistical procedures are given in Appendix~\ref{app:statistical-protocol}.

\subsection{Performance relative to KSW}
\label{sec:results-ksw}
\begin{table}[bt]
\centering
\begin{tabular}{lccccc}
\multicolumn{6}{c}{{\sc Gaussian-only RMSE ($f_{\rm NL}=0$)}} \\
\toprule
Condition & $\sigma_F$ & KSW & HCNN & DS & GT \\
\midrule
clean            & 46.8 & $\mathbf{48.2}^{+3.5}_{-3.6}$ & $57.6^{+4.5}_{-4.5}$ & $59.6^{+4.2}_{-4.0}$ & $58.0^{+4.2}_{-4.4}$ \\
+ noise          & 53.3 & $\mathbf{54.0}^{+3.4}_{-3.3}$ & $62.2^{+4.2}_{-4.1}$ & $60.8^{+3.4}_{-3.5}$ & $75.1^{+5.3}_{-5.5}$ \\
+ masking        & ---  & $\mathbf{58.0}^{+4.3}_{-4.7}$ & $71.4^{+5.4}_{-5.3}$ & $69.0^{+4.8}_{-4.8}$ & $71.3^{+5.4}_{-5.6}$ \\
+ noise, masking & ---  & $\mathbf{67.2}^{+4.0}_{-4.1}$ & $83.4^{+5.0}_{-5.1}$ & $77.1^{+4.4}_{-4.5}$ & $96.2^{+6.7}_{-6.5}$ \\
\bottomrule \\
\multicolumn{6}{c}{{\sc Full-range RMSE ($|f_{\rm NL}|\leq1000$)}} \\
\toprule
Condition & $\sigma_F$ & KSW & HCNN & DS & GT \\
\midrule
clean            & ---  & $105.5^{+8.7}_{-8.4}$ & $63.0^{+4.5}_{-4.4}$ & $\mathbf{62.0}^{+4.0}_{-4.2}$ & $64.5^{+3.9}_{-4.0}$ \\
+ noise          & ---  & $103.0^{+7.4}_{-7.0}$ & $71.7^{+4.3}_{-4.6}$ & $\mathbf{62.8}^{+3.5}_{-3.6}$ & $81.1^{+5.0}_{-5.1}$ \\
+ masking        & ---  & $119.8^{+10.6}_{-10.0}$ & $79.4^{+5.1}_{-5.1}$ & $\mathbf{73.6}^{+4.5}_{-4.8}$ & $77.8^{+4.6}_{-5.0}$ \\
+ noise, masking & ---  & $121.1^{+6.8}_{-6.9}$ & $95.7^{+5.6}_{-5.9}$ & $\mathbf{81.8}^{+4.7}_{-4.9}$ & $98.6^{+5.5}_{-5.8}$ \\
\bottomrule
\end{tabular}
\caption{Test RMSE in units of $f_{\rm NL}$. ML entries are five-run ensembles of the fiducial configurations, not selections over configurations. Errors indicate $95\%$ sky-bootstrap confidence intervals and exclude training-run variability. The full-sky Fisher uncertainty $\sigma_F=F^{-1/2}$ is shown only for the unmasked Gaussian evaluation.
Bold identifies the lowest RMSE
in each row.}
\label{tab:ksw_vs_ml}
\end{table}

Table~\ref{tab:ksw_vs_ml} shows the RMSE performances of the KSW and fiducial ML ensembles on both Gaussian-only maps and maps spanning $|f_{\rm NL}| \leq 1000$ (full-range). On Gaussian-only maps ($f_{\rm NL} = 0$), KSW has the lowest RMSE in all four conditions. On the full sky, the KSW errors of $48.2$ and $54.0$ are respectively $3.0\%$ and $1.3\%$ above the Fisher uncertainties of $46.8$ and $53.3$. They are consistent with saturation of the full-sky bound at the sampling precision of this test. Under masking, KSW remains the strongest measured baseline, but the diagonal weighting is no longer the exact inverse covariance, which prevents us from inferring optimality from this comparison (see Appendix~\ref{app:ksw-checks} for details). For the ML ensembles, the best Gaussian-only RMSE exceeds KSW's by approximately $13$--$20\%$, depending on the condition. Note, however, that a small RMSE at $f_{\rm NL}=0$ does not necessarily imply a high sensitivity to primordial non-Gaussianity: narrowing the training distribution can reduce the error at zero at the expense of the response to a nonzero signal (see Appendix~\ref{app:training-range}).

\begin{figure}[bt]
\centering
\includegraphics[width=\textwidth]{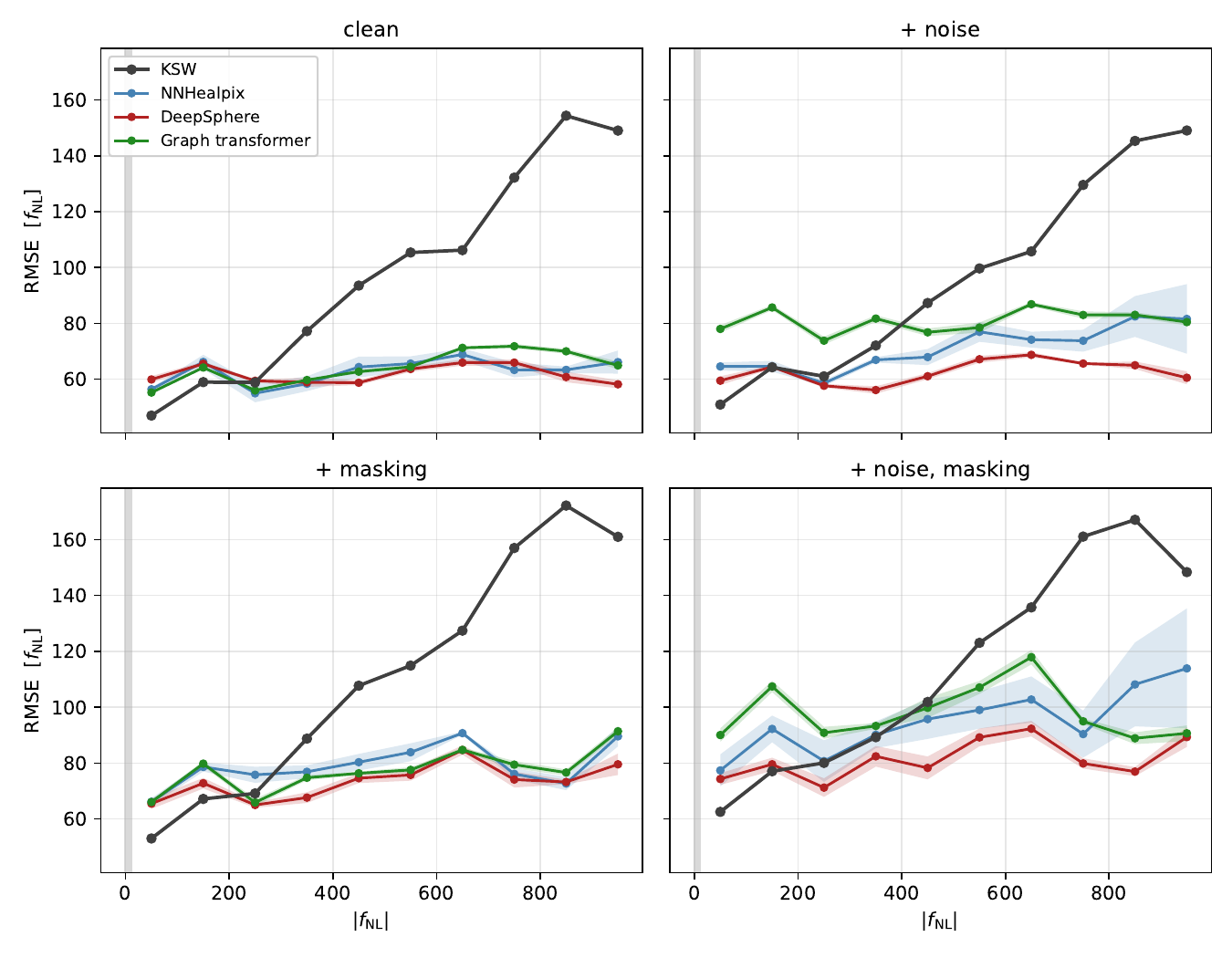}
\caption{RMSE in bins of $|f_{\rm NL}|$ for KSW and the three fiducial ML ensembles. Shading around the ML curves uses the standard error of the five individual runs' per-bin RMSEs, centred on the ensemble curve as a training-variability diagnostic. The grey region marks the Planck 2018 temperature-polarization measurement $f_{\rm NL}^{\rm local} = -0.9 \pm 5.1$ \cite{Planck:2019kim}.}%
\label{fig:rmse_vs_fnl}
\end{figure}

\begin{figure}[bt]
\centering
\includegraphics[width=\textwidth]{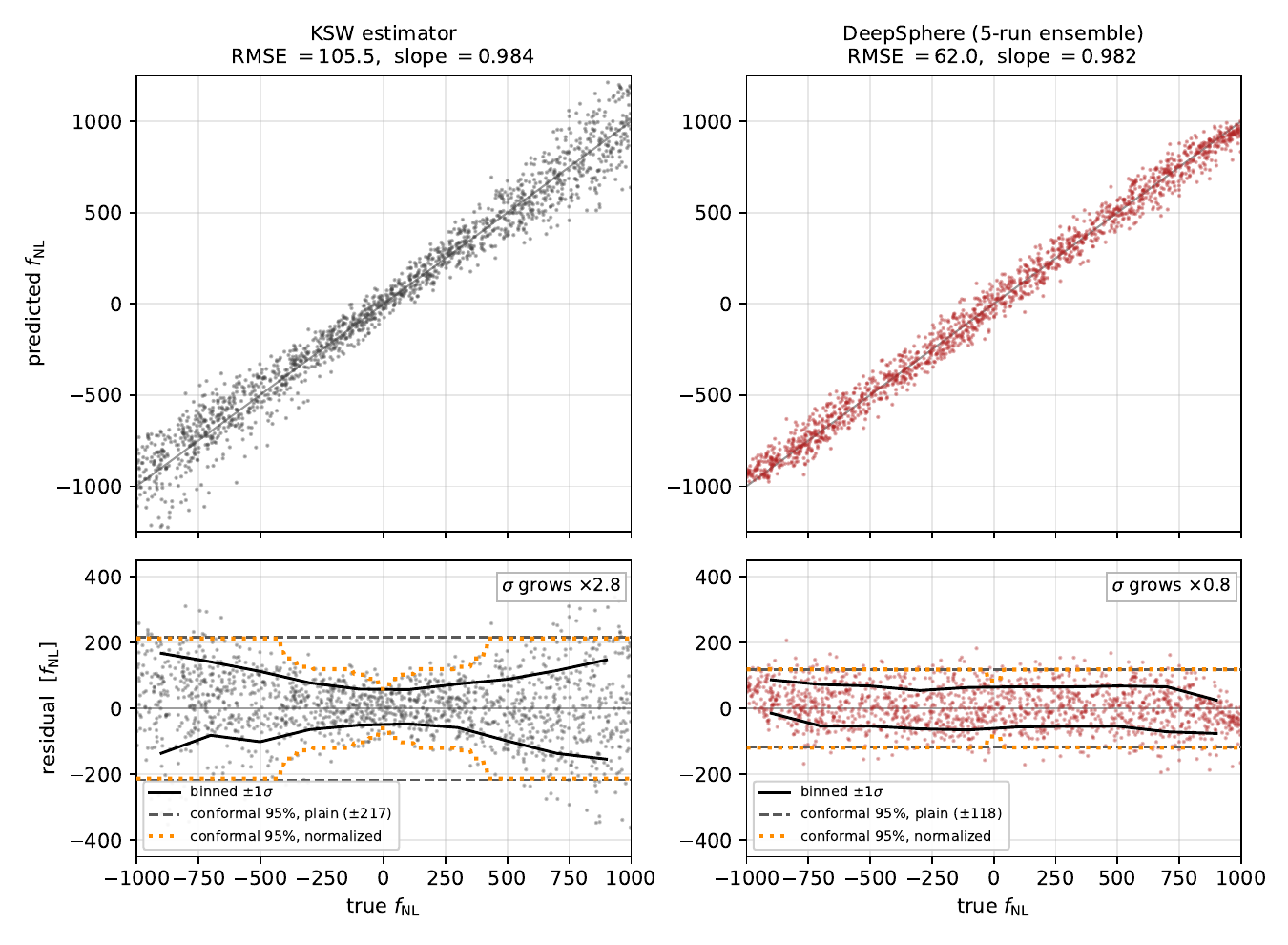}
\caption{Truths-predictions (top) and truths-residuals (bottom) relations on clean maps for KSW (left) and the five-run DS ensemble (right). In the bottom panel, black solid lines show the binned residual envelope at $\pm1$ standard deviation about the bin mean. Gray dashes and orange dotted line illustrate constant-width and amplitude-normalized prediction bands from one calibration/evaluation partition, respectively.}
\label{fig:preds_residuals}
\end{figure}

\medskip
Conversely, over $|f_{\rm NL}|\leq1000$, all ML ensembles outperform the KSW baseline by factors of $1.6$--$1.7$ and $1.2$--$1.5$ on clean maps and under noise$+$masking, respectively. Figure~\ref{fig:rmse_vs_fnl} shows a strong increase in KSW RMSE with $|f_{\rm NL}|$, while the RMSEs of the ML ensembles vary much less over $|f_{\rm NL}|$. The increase in the KSW RMSE is expected, since the estimator variance receives an additional $f_{\rm NL}$-dependent contribution beyond the Gaussian-limit Fisher prediction~\cite{Creminelli:2006gc,Smith:2012ta}. The ML ensembles outperform the KSW at $|f_{\rm NL}| \gtrsim 250$ and $400$ on clean maps and under noise$+$masking, respectively. As shown in Figure~\ref{fig:rmse_vs_fnl}, the errors of the neural-network estimators depend much less strongly on the signal amplitude than those of the KSW baseline. The resulting crossover, however, occurs at amplitudes well beyond the range favored by current observations. The full-range comparison therefore probes the robustness of the estimators to appreciable non-Gaussianity, rather than demonstrating improved sensitivity in the observationally relevant regime. We emphasize that the comparison is made against our implemented KSW baseline, not against all possible extensions of bispectrum-based estimators (see Appendix~\ref{app:ksw-excess-variance}). Correspondingly, the ratio of full-range to Gaussian-only RMSE is $1.80$--$2.19$ for KSW and $1.03$--$1.15$ for the ML ensembles (see Table~\ref{tab:degradation}). Similar trend can be seen in Figure~\ref{fig:preds_residuals}: the KSW residual envelope widens by about a factor of $2.8$ from $|f_{\rm NL}| \approx 0$ to $1000$, whereas the envelopes from ML ensembles are comparatively uniform (see Appendix~\ref{sec:uncertainty} for details).

\begin{table}[bt]
\centering
\begin{tabular}{lcccc}
\multicolumn{5}{c}{{\sc Full-range RMSE / Gaussian-only RMSE}} \\
\toprule
Condition & KSW & HCNN & DS & GT \\
\midrule
clean & $2.19^{+0.22}_{-0.19}$ & $1.09^{+0.04}_{-0.03}$ &
$\mathbf{1.04}^{+0.03}_{-0.03}$ & $1.11^{+0.05}_{-0.04}$ \\
+ noise & $1.91^{+0.16}_{-0.14}$ & $1.15^{+0.06}_{-0.06}$ &
$\mathbf{1.03}^{+0.04}_{-0.04}$ & $1.08^{+0.04}_{-0.03}$ \\
+ masking & $2.07^{+0.22}_{-0.19}$ & $1.11^{+0.04}_{-0.04}$ &
$\mathbf{1.07}^{+0.04}_{-0.03}$ & $1.09^{+0.05}_{-0.04}$ \\
+ noise, masking & $1.80^{+0.12}_{-0.11}$ & $1.15^{+0.05}_{-0.04}$ &
$1.06^{+0.04}_{-0.04}$ & $\mathbf{1.03}^{+0.03}_{-0.03}$ \\
\bottomrule
\end{tabular}
\caption{Full-range RMSE divided by Gaussian-only RMSE. Errors delimit paired $95\%$ sky-bootstrap intervals. The intervals include unity for DS under noise and GT under noise$+$masking, so no increase is resolved in those two cells at this level. ML intervals condition on the five trained members. Bold identifies the lowest ratio of full-range to Gaussian-only RMSE.
}
\label{tab:degradation}
\end{table}

\medskip
The three architectures have comparable full-range RMSEs on clean maps, but their performance becomes increasingly differentiated once observational effects are introduced. In particular, DS exhibits the smallest relative degradation under noise and masking, whereas HCNN and GT are more strongly affected by the combined contamination. GT is more sensitive to noise than to masking, in contrast to HCNN and DS. Thus, the relative performance of the architectures depends not only on their ability to extract non-Gaussian information from idealized maps, but also on their robustness to different observational effects. We investigate the dependence of these differences on training variability, architectural choices and computational resources in the following subsections.

\subsection{Training variability and ensembling}
\label{sec:ensemble-explained}

\begin{table}[bt]
\centering
\begin{tabular}{lccc}
\multicolumn{4}{c}{{\sc Single-run RMSE (Ensemble RMSE)}} \\
\toprule
Condition & HCNN & DS & GT \\
\midrule
clean            & $71.3 \pm 2.2$ (63.0)
                 & $66.8 \pm 0.4$ ({\bf 62.0})
                 & $\mathbf{65.7} \pm 0.3$ (64.5) \\
+ noise          & $80.6 \pm 3.2$ (71.7)
                 & $\mathbf{67.1} \pm 0.6$ ({\bf 62.8})
                 & $83.6 \pm 0.9$ (81.1) \\
+ masking        & $89.2 \pm 1.6$ (79.4)
                 & $\mathbf{79.7} \pm 1.5$ ({\bf 73.6})
                 & $79.7 \pm 0.5$ (77.8) \\
+ noise, masking & $116.5 \pm 8.2$ (95.7)
                 & $\mathbf{89.0} \pm 2.5$ ({\bf 81.8})
                 & $103.2 \pm 1.2$ (98.6) \\
\bottomrule
\end{tabular}
\caption{Full-range RMSE before (without parentheses; mean $\pm$ standard error) and after (within parentheses) prediction averaging over five runs~\cite{NIPS1994_b8c37e33}. Bold identifies the lowest RMSE in each row and entry.}
\label{tab:ensemble}
\end{table}

Table~\ref{tab:ensemble} shows how averaging predictions improves all twelve architecture--condition combinations. Relative to the mean single-run RMSE, the reduction is approximately $11$--$18\%$ for HCNN, $6$--$8\%$ for DS and $2$--$5\%$ for GT. The single-run spread is strongly configuration dependent. For example, HCNN under noise$+$masking ranges from $99.7$ to $144.1$, wider than several architecture-level differences in Table~\ref{tab:ksw_vs_ml}. GT is more reproducible across the five runs in each condition. Training variability must therefore be assessed alongside sky-sampling uncertainty, rather than assumed negligible or assumed dominant for every model.

\medskip
The benefit of ensembling is sufficiently architecture-dependent to change the relative ordering of the models. For clean maps, GT gives the lowest mean single-run RMSE, whereas DS gives the lowest ensemble RMSE. Although the differences in this condition are small, this reversal illustrates that single-run performance and ensemble performance are distinct benchmarking criteria. An architecture that produces more reproducible individual predictions does not necessarily yield the most accurate ensemble.

\medskip
For approximately equal residual variances, negligible residual means and mean pairwise residual correlation $\rho$, an ensemble of $N$ models has the approximate RMSE ratio~\cite{JMLR:v6:brown05a}
\begin{align}
\frac{\mathrm{RMSE}_{\rm ensemble}}{\mathrm{RMSE}_{\rm single}}
\simeq \sqrt{\rho+\frac{1-\rho}{N}}.
\label{eq:ensemble-correlation}
\end{align}
On clean maps, the measured mean pairwise Pearson correlations of the residuals are $0.727$, $0.831$ and $0.959$ for HCNN, DS and GT, respectively. For $N=5$, Eq.~\eqref{eq:ensemble-correlation} predicts RMSE ratios of $0.884$, $0.930$ and $0.984$, close to the measured values of $0.883$, $0.928$ and $0.982$. The predicted and measured RMSE reductions differ by less than $0.3$ percentage points in each case. GT's more strongly correlated residuals are therefore consistent with its smaller gain from ensembling. This comparison concerns residual correlations, not merely the spread of scalar run-level RMSEs. While the computational cost of an ensemble increases linearly with the number of models $N$, the improvement in RMSE diminishes as $N$ increases, as shown in Eq.~\eqref{eq:ensemble-correlation}. Considering this trade-off between computational cost and estimation accuracy, we adopt $N=5$ throughout this study.

\subsection{Attention and positional encoding}
\label{sec:architecture-ablations}
We next separate two design questions: whether an attention block improves HCNN and DS, and whether absolute or relative spatial information is preferable within that block. These experiments compare five-run ensembles under the same observing conditions.

\subsubsection{Effect of the attention block}
\label{sec:attn-ablation}
\begin{table}[bt]
\centering
\begin{tabular}{lcc}
\multicolumn{3}{c}{{\sc Gaussian-only RMSE: Attention (No Attention)}} \\
\toprule
Condition & HCNN & DS \\
\midrule
clean & {\bf 57.6}$^\ast$ (64.6) & 59.6 ({\bf 56.7}$^\ast$) \\
+ noise & {\bf 62.2}$^\ast$ (83.2) & {\bf 60.8}$^\ast$ (66.9) \\ 
+ masking & {\bf 71.4} (72.7) & {\bf 69.0} (71.4) \\ 
+ noise, masking & {\bf 83.4}$^\ast$ (95.5) & {\bf 77.1}$^\ast$ (88.1) \\
\bottomrule \\
\multicolumn{3}{c}{{\sc Full-range RMSE: Attention (No Attention)}} \\
\toprule
Condition & HCNN & DS \\
\midrule
clean & {\bf 63.0}$^\ast$ (71.7) & {\bf 62.0}$^\ast$ (65.8) \\
+ noise & {\bf 71.7}$^\ast$ (90.7) & {\bf 62.8}$^\ast$ (74.2) \\ 
+ masking & {\bf 79.4} (83.6) & {\bf 73.6}$^\ast$ (79.9) \\ 
+ noise, masking & {\bf 95.7} (104.5) & {\bf 81.8}$^\ast$ (95.9) \\
\bottomrule
\end{tabular}
\caption{Ensemble RMSE with (without parentheses) and without (within parentheses) attention. Bold identifies the lower RMSE in each architecture and condition. An asterisk indicates a statistically significant difference between configurations beyond random training variability (unadjusted two-sided permutation $p < 0.05$).}%
\label{tab:attn_ablation}
\end{table}

\medskip
Table~\ref{tab:attn_ablation} shows the performance impact of removing attention blocks, which reduces the parameter count by 17\% for HCNN and 32\% for DS. Attention lowers the point estimate in fifteen of the sixteen comparisons.\footnote{The one reversed comparison is clean DS at $f_{\rm NL}=0$, where removing attention reduces RMSE from $59.6$ to $56.7$ with nominal $p=0.02$.} The largest full-range reductions occur with noise: $\Delta_{\rm attention} \equiv \mathrm{RMSE}_\textrm{no-attention} - \mathrm{RMSE}_\textrm{attention} =$ $19.0$ for HCNN under noise alone and $14.1$ for DS under noise$+$masking. Masking alone gives smaller reductions, $\Delta_{\rm attention} = $ $4.2$ and $6.3$, respectively.

\medskip
Note that not every improvement is resolved against training variability. For HCNN with both noise and masking, the full-range gain is $\Delta_{\rm attention} = $ $8.8$. Its paired sky-bootstrap interval is $[4.3,13.4]$. While this indicates a statistically significant improvement for the trained ensembles, the run-level permutation test yields $p=0.12$, providing weaker evidence for an improvement across individual training runs.

\medskip
Since removing the attention blocks also reduces the number of trainable parameters, this comparison does not isolate the effect of the attention mechanism from that of the additional model capacity. Nevertheless, the results show that incorporating attention is a practically effective architectural choice for the configurations considered here, particularly in the presence of instrumental noise.

\subsubsection{Positional encoding and rotational consistency}
\label{sec:pe-ablation}

\begin{table}[bt]
\centering
\begin{tabular}{lcc}
\multicolumn{3}{c}{\sc Full-range RMSE: Geodesic Bias (XYZ Fourier)} \\
\toprule
Condition & HCNN & DS \\
\midrule
clean            & \textbf{63.0} (65.2)
                 & \textbf{62.0} (62.3) \\
+ noise          & \textbf{71.7} (78.3)
                 & 62.8 (\textbf{61.9}) \\
+ masking        & \textbf{79.4} (80.2)
                 & 73.6 (\textbf{72.1}) \\
+ noise, masking & 95.7 (\textbf{92.3})
                 & \textbf{81.8} (86.3) \\
\bottomrule
\end{tabular}
\caption{Encoding comparison between geodesic-distance bias (without parentheses) and XYZ Fourier feature (within parentheses) using full-range ensemble RMSE. Bold identifies the lower RMSE in each architecture and condition.}
\label{tab:pe_ablation}
\end{table}

For a statistically isotropic signal on the full sky, the estimated $f_{\rm NL}$ should be invariant under rotations of the input map. In this section, we investigate how the choice of positional encoding affects both rotational consistency and estimation accuracy.

\medskip
First, we check the effect of positional encoding by comparing a geodesic-distance bias with the XYZ Fourier encoding, both with attention enabled. The former depends only on pair separation, while the latter refers to an absolute coordinate frame. Their full-range RMSE ordering changes with architecture and observing condition (Table~\ref{tab:pe_ablation}). In HCNN, a geodesic-distance bias tends to give lower values of RMSE in most conditions, except noise$+$masking. In DS, on the other hand, the two encodings give only a minor difference.

\begin{table}[bt]
\centering
\begin{tabular}{lcc}
\multicolumn{3}{c}{{\sc Rotational Spread: Geodesic Bias (XYZ Fourier)}} \\
\toprule
Condition & HCNN & DS \\
\midrule
clean & $\mathbf{3.31 \pm 0.54}$ ($8.20 \pm 0.58$)
   & $\mathbf{0.99 \pm 0.45}$ ($5.12 \pm 0.39$) \\
\bottomrule
\end{tabular}
\caption{Rotational prediction spread on clean maps, in units of $f_{\rm NL}$, reported as the mean and standard error across five training runs. For each architecture, the two sets of five runs do not overlap, yielding the smallest attainable with five runs per configuration two-sided permutation-test $p$-value of $p=2/252=0.008$.}
\label{tab:tta}
\end{table}

\medskip
Then, we test rotational consistency on clean maps by comparing predictions under quarter-turn rotations about the polar axis, implemented as exact HEALPix pixel permutations without interpolation. For each test map, we compute the standard deviation of the four predictions obtained at these orientations. The rotational spread is defined as the average of these standard deviations over the test maps and is evaluated separately for each of the five training models. Unlike the RMSE, this metric is computed from the predictions alone with no reference to the true $f_{\rm NL}$ but measures the sensitivity of the predicted $f_{\rm NL}$ to the orientation of the input map. As shown in Table~\ref{tab:tta}, the XYZ Fourier encoding increases the rotational spread by $4.9 \pm 0.8$ for HCNN and $4.1 \pm 0.6$ for DS, in units of $f_{\rm NL}$. For both architectures, there is no overlap between the two sets of five runs. Although neither encoding consistently achieves a lower RMSE (Table~\ref{tab:pe_ablation}), the XYZ Fourier encoding consistently degrades rotational consistency, as expected from its dependence on absolute pixel coordinates.

\medskip

\subsection{Accuracy--cost trade-offs}
\label{sec:param-matching}

\begin{figure}[tbp]
\centering
\includegraphics[width=\textwidth]{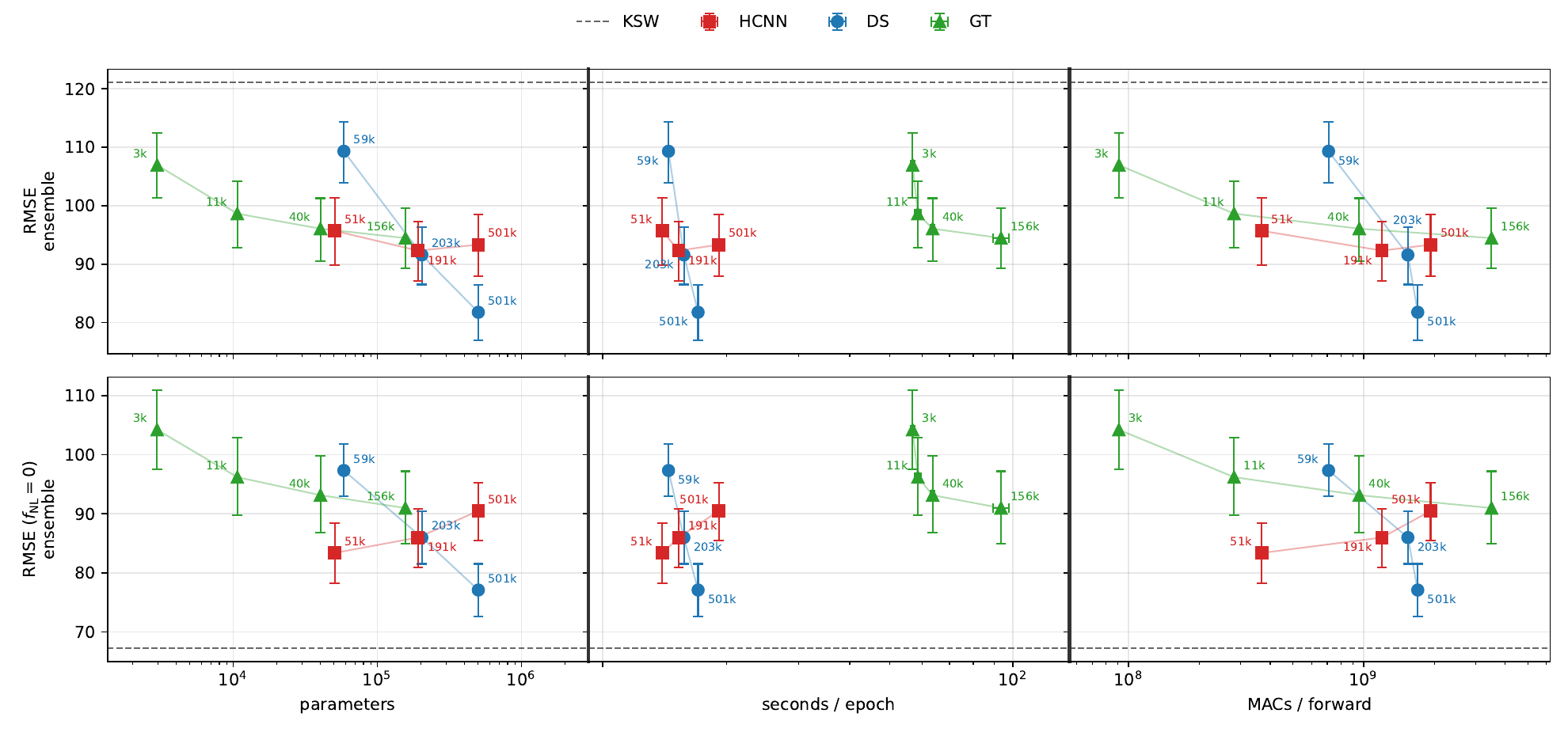}
\caption{Accuracy--cost comparisons under the noise$+$masking condition. The three columns show the RMSE as a function of parameter count (left), mean training time per epoch (middle), and analytically computed multiply-accumulate operations (MACs) per forward pass (right). The top and bottom rows show the results over the full $f_{\rm NL}$ range and for Gaussian-only maps, respectively. Filled markers indicate the five-run ensemble RMSE, with $95\%$ sky-bootstrap confidence intervals evaluated with the trained models held fixed. Horizontal error bars in the middle column indicate the standard error of the mean training time per epoch across runs. The MAC counts include convolution, attention, and linear layers but exclude graph gather/scatter operations. Labels next to the markers indicate parameter counts. Dashed horizontal lines indicate the KSW RMSE.}
\label{fig:scaling}
\end{figure}

The comparisons above demonstrate that the estimation accuracy depends on both the network architecture and its training configuration. An important practical question is therefore how the relative performance of the three architectures changes with the available computational resources. Since networks with comparable parameter counts can have substantially different computational requirements, we consider three complementary measures of model cost: the number of trainable parameters, the measured training time per epoch, and the analytic number of multiply-accumulate operations per forward pass (MACs/forward).

\medskip
In Figure~\ref{fig:scaling}, we compare these measures against the five-run ensemble RMSE for the noise$+$masking condition. At relatively small parameter counts, GT achieves competitive accuracy, illustrating its parameter efficiency. This advantage, however, does not translate directly into computational efficiency: GT generally requires more arithmetic operations and longer training times per epoch than HCNN at comparable model sizes. HCNN therefore remains attractive when training time is an important consideration.

\medskip
DS exhibits the strongest improvement in estimation accuracy as the model capacity increases. Its full-range RMSE decreases from approximately 110 at 59k parameters to 82 at 501k parameters, ultimately outperforming the largest HCNN and GT configurations considered here. While the improvement becomes marginal toward the upper end of the tested model sizes for HCNN and GT, DS continues to benefit from increasing capacity within the explored range.

\medskip
These results illustrate that the relative merits of the three architectures depend on the performance criterion and the available computational budget. GT provides competitive accuracy with relatively few parameters, HCNN offers comparatively short training times per epoch, and DS achieves the highest accuracy among the configurations tested. Together with the architecture-dependent benefits of ensembling discussed in Sec.~\ref{sec:ensemble-explained}, this comparison highlights the importance of assessing estimation accuracy, reproducibility, and computational cost jointly.

\section{Summary}
\label{sec:summary}

We compared a pixel-based HEALPix Convolutional Neural Network (HCNN), DeepSphere (DS), and a hierarchical HEALPix graph transformer (GT) with a Komatsu-Spergel-Wandelt (KSW) bispectrum baseline on simulated CMB temperature maps. The observing conditions include noise and Galactic masking introduced separately and together. We tested our results both near the Gaussian limit and a broad training range of $|f_{\rm NL}| \leq 1000$.

\medskip
At $f_{\rm NL}=0$, KSW has the lowest RMSE in all four conditions. On the full sky its error is $1.3$--$3.0\%$ above the analytic Fisher uncertainty, consistent with saturation at the sampling precision of the evaluation. No exact masked-sky bound is established here. Across $|f_{\rm NL}|\leq1000$, the fiducial DS ensemble instead has the lowest estimate, improving on the implemented KSW baseline by factors of $1.48$--$1.70$. The networks' errors depend much less strongly on signal amplitude, but the crossover occurs well outside the near-zero regime motivated by observations. Thus the present gain is in broad-range robustness, not improved small-signal sensitivity.

\medskip
Training variability is an important part of this comparison. Averaging five predictions improves all three architectures, but the benefit is largest for HCNN and smallest for GT. On clean maps, the ordering of single-run means differs from that of ensembles; the measured residual correlations are consistent with this difference. Reproducibility and ensemble accuracy should therefore be reported separately, with sky-sampling uncertainty distinguished from variation across training runs.

\medskip
The architectural controls reveal complementary effects. Attention lowers the RMSE in fifteen of sixteen comparisons, with particularly large gains in noisy conditions, although not all gains are resolved against training variability. Geodesic bias does not uniformly outperform the XYZ Fourier encoding in RMSE, but gives substantially smaller prediction spread under the tested rotations. Parameter matching changes the architecture ordering, and larger models can encounter optimization failures. Measured training time also ranks models differently from analytic arithmetic cost, underscoring the need for an explicit computational budget.

\medskip
Taken together, our results reveal complementary strengths of the three spherical architectures. DS achieves the lowest full-range RMSE in all four observing conditions for the fiducial configurations and benefits most strongly from increasing model capacity within the tested range. HCNN shows a larger sensitivity to training initialization but gains substantially from ensemble averaging. GT, in contrast, provides competitive accuracy with relatively few trainable parameters and exhibits greater run-to-run reproducibility, although its computational cost and sensitivity to instrumental noise limit its performance in the present comparison. Thus, no single measure of performance is sufficient to characterize the relative merits of these architectures.

\medskip
Our conclusions are subject to the adopted angular resolution, simulated observing conditions, and training budgets. Extending this benchmark toward realistic CMB observations will require higher-resolution simulations, a more comprehensive treatment of observational effects, and the inclusion of polarization. Further investigations of the scale dependence of the extracted non-Gaussian information would also help clarify the physical origin of the differences between the architectures. More generally, our results demonstrate the importance of benchmarking learned cosmological estimators not only in terms of their estimation accuracy, but also in terms of their robustness, reproducibility, and computational requirements.

\acknowledgments
SK is supported by the Basic Science Research Program through the National Research Foundation of Korea (NRF) Grant (RS-2026-25538592). 
SK and JG are supported in part by the Basic Science Research Program through NRF Grant (RS-2024-00336507). 
JG is further supported by the Ewha Womans University Research Grant of 2026 (1-2026-0486-001-1). 
SEH is supported by the Korea Astronomy and Space Science Institute grant funded by the Korean government [Korea AeroSpace Administration (KASA), 2026183201]. 
CK is supported by the Basic Science Research Program through NRF Grant (RS-2024-00394623).
JG is grateful to the Asia Pacific Center for Theoretical Physics for hospitality while this work was under progress.

\medskip
The authors used Anthropic's Claude (Opus 5 series) and OpenAI's ChatGPT (GPT-6 Astra) for language editing, and Claude to assist with code development, debugging, and refactoring. All methodological decisions, including those concerning the network architectures, were made by the authors. The authors reviewed all AI-assisted text, reviewed and tested all AI-assisted code, and take full responsibility for the content of this manuscript.

\appendix

\section{Training configuration}
\label{app:training-config}

The optimization settings for each architecture are summarized in Table~\ref{tab:training-config}. No additional hyperparameter tuning is performed for this comparison. All models are trained for $300$ epochs by minimizing the mean squared error, and the checkpoint with the lowest validation error is selected for evaluation. The cosine learning-rate schedules decay to $10^{-6}$ over the full $300$ epochs. Further details are given in Sec.~\ref{sec:common} and Table~\ref{tab:architectures}.

\begin{table}[b]
\centering
\begin{tabular}{lccc}
\toprule
 & HCNN & DS & GT \\
\midrule
Optimizer              & Adam             & AdamW               & AdamW \\
Initial learning rate          & $1\times10^{-3}$ & $1.93\times10^{-4}$ & $3\times10^{-4}$ \\
Schedule               & cosine           & cosine              & constant \\
Weight decay           & $0$              & $10^{-2}$           & $10^{-2}$ \\
Batch size             & $32$             & $32$                & $8$ \\
\bottomrule
\end{tabular}
\caption{Optimization settings for the three architectures. For the largest HCNN models in Sec.~\ref{sec:param-matching}, the initial learning rate is reduced from $10^{-3}$ to $3\times10^{-4}$, as those models do not train at the higher rate.}
\label{tab:training-config}
\end{table}

\section{Statistical comparisons and uncertainty diagnostics}
\label{app:statistical-protocol}

During the
comparisons of ensemble RMSE, we also report two-sided permutation tests over training runs~\cite{10.1214/088342304000000396}.
For any two sets of five-run configurations, $A$ and $B$, we use the difference in ensemble RMSE, $\Delta_{\rm obs}=\mathrm{RMSE}_A-\mathrm{RMSE}_B$, as the test statistic.
Under the null hypothesis that the pooled run predictions are exchangeable between configuration labels, we enumerate all $_{10}\mathrm{C}_5 = 252$
allocations to groups of five. For each allocation $\pi =(A',B')$, we average predictions within each group before recomputing the difference $\Delta_\pi \equiv \mathrm{RMSE}_{A'}-\mathrm{RMSE}_{B'}$. The two-sided permutation $p$-value is
\begin{align}
p=\frac{1}{_{10}\mathrm{C}_5}
\sum_{\pi}%
\mathbf{1}\!\left(|\Delta_\pi|\geq|\Delta_{\rm obs}|\right),
\end{align}
where $\mathbf{1}$ is the indicator function.
The smallest attainable value is $2/252\simeq
0.008$.

\begin{table}[bt]
\centering
\begin{tabular}{lcccc}
\multicolumn{5}{c}{\sc Standard Errors: Map-jackknife | Sky-bootstrap | Run-jackknife} \\
\toprule
Condition & KSW & HCNN & DS & GT \\
\midrule
clean & 2.50 | 4.40 | - & 1.11 | 2.23 | 1.39 & 1.10 | 2.14 | 0.42 & 1.09 | 2.00 | 0.13 \\
+ noise & 2.44 | 3.73 | - & 1.31 | 2.25 | 2.53 & 1.11 | 1.80 | 0.68 & 1.47 | 2.59 | 0.86 \\
+ masking & 2.85 | 5.28 | - & 1.44 | 2.57 | 2.16 & 1.34 | 2.44 | 1.89 & 1.38 | 2.40 | 0.42 \\
+ noise, masking & 2.60 | 3.47 | - & 1.84 | 2.89 | 6.47 & 1.57 | 2.48 | 1.84 & 1.98 | 2.87 | 0.71 \\
\bottomrule
\end{tabular}
\caption{Standard errors of the full-range ensembled RMSEs from
the delete-one-map jackknife (map-jackknife), the bootstrap of independent skies (sky-bootstrap), and the jackknife of five runs (run-jackknife) in the units of $f_{\rm NL}$. See the main texts for details.}%
\label{tab:jackknife}
\end{table}

\medskip
Table~\ref{tab:jackknife} shows the standard errors (SEs) from both the resampling of maps/skies and
ensemble membership. 
First, about the resampling SEs, the
sky-bootstrap SE is the standard deviation of RMSE across $10^{4}$ resamples of the $300$ independent skies, retaining all maps from each selected sky. On the other hand, the 
map-jackknife
SE is estimated by removing
one of the $1500$ maps at a time and ignores within-sky dependence.
Next, about the ensemble membership, the
run-jackknife SE is obtained by removing each of the five ensemble members in turn and recomputing the mean prediction and RMSE~\cite{Efron:1986hys}.

\medskip
Accounting for shared skies increases the estimated sampling SE by factors of $1.3$--$2.0$ relative to map deletion. The estimated sky-bootstrap SE exceeds the run-jackknife SE for DS and GT in every condition. For HCNN, the run-jackknife estimate is larger only under noise and noise$+$masking, by factors of $1.1$ and $2.2$, respectively. These comparisons describe the relative sizes of the diagnostics, not a precise allocation of total uncertainty to sampling and training.

\section{Additional KSW checks}
\label{app:ksw-checks}

\subsection{Full-sky and masked-sky filtering}

On the full sky with isotropic noise, diagonal harmonic weighting implements the inverse covariance for the adopted model. The estimator's measured response agrees with the analytic full-sky normalization to better than $0.2$\%. Replacing the diagonal filter with an iterative Wiener filter solved by conjugate gradient changes the full-sky Gaussian-limit result by less than $0.5\%$. The Gaussian-only RMSE is $1.3$--$3.0\%$ above the analytic uncertainty, consistent with the sampling precision of the available skies.

\medskip
Masking couples harmonic modes, so neither this diagonal weighting nor a simple $f_{\rm sky}$ rescaling establishes the exact masked-sky bound. We therefore leave the corresponding $\sigma_F$ entries blank in Table~\ref{tab:ksw_vs_ml}. In particular, a calibrated finite-sample RMSE should not be presented as a rigorous bound without establishing the relevant unbiased response and accounting for sampling uncertainty.

\medskip
We also tested an iterative Wiener filter under noise and masking. The filtering system was solved by conjugate gradient. On the same full-range skies, its RMSE is $132.6$, compared with $121.1$ for diagonal weighting. The paired difference is $+11.5$, with a $95\%$ interval of $[+9.7,+13.2]$. On Gaussian-only maps, the corresponding RMSEs are $61.8$ and $62.5$, with a difference of $-0.7$ and an interval of $[-2.1,+0.5]$. The Gaussian comparison uses a different set of maps from Table~\ref{tab:ksw_vs_ml}. These two values should therefore be compared with each other, not with the table's diagonal-baseline value of $67.2$.

\medskip
These results do not test the performance of exact masked-sky inverse-covariance weighting, because the Wiener implementation approximates the noise covariance. It uses the mean noise power over the upper half of the multipole range to construct a pixel-diagonal noise operator. This replaces the multipole-dependent spectrum of Eq.~\eqref{eq:noise} with a white-noise approximation, whereas the simulations retain the rise proportional to $\ell^{-\alpha}$ below $\ell_{\rm knee}$.

\medskip
A comparison with the uncertainty inferred from the Fisher normalization also indicates a discrepancy. The ratio of measured scatter to this uncertainty is $1.01$ for unmasked diagonal weighting, compared with $1.13$ and $1.14$ for Wiener weighting without and with a mask, respectively. The similar discrepancies in the latter two cases are consistent with a noise-model mismatch rather than an effect of masking alone. They do not, however, exclude effects from regularization, conjugate-gradient convergence or other implementation choices. We therefore retain the diagonal baseline and do not report an exact masked-sky bound.

\medskip
A revised inverse-covariance filter would need to match the simulated noise spectrum, its finite harmonic bandwidth, masking and any regularization. In particular, the band-limited flat-spectrum noise component is not independent pixel noise. This matched-filter validation remains outstanding.

\subsection{Amplitude dependence of KSW errors}
\label{app:ksw-excess-variance}

We summarize the measured amplitude dependence by fitting the conditional mean squared error,
\begin{align}
\mathbb{E}\!\left[(\hat f_{\rm NL}-f_{\rm NL})^2\mid f_{\rm NL}\right]
\simeq \sigma_0^2+\sigma_1^2 f_{\rm NL}^2,
\label{eq:excess-variance}
\end{align}
through a regression of squared KSW residuals on $f_{\rm NL}^2$ over the $1500$ full-range test maps. Table~\ref{tab:excess-variance} reports the coefficients with $95\%$ bootstrap intervals over the $300$ independent skies. The amplitude-dependent coefficient is positive in every condition. Although the fitted response slopes are close to unity ($0.966$--$0.984$), this second moment includes squared bias as well as variance. The intercept agrees closely with the Gaussian-only RMSE under noise ($53.8$ versus $54.0$), but is $11$--$15\%$ higher in the other conditions. We therefore treat this fit as a summary of the full-range errors, not an exact variance decomposition.

\medskip
The substantial amplitude-dependent contribution to the KSW error also indicates that the performance gap observed in the full-range comparison could be reduced by estimators specifically designed for appreciable non-Gaussianity. A quantitative comparison with such estimators is beyond the scope of the present benchmark.

\medskip
To illustrate the sensitivity of the comparison to amplitude-dependent errors, we leave $\sigma_0$ fixed and multiply the fitted $f_{\rm NL}^2$ term by a prescribed residual fraction $\mathcal{R}$. The resulting full-range projection is
$[\sigma_0^2+\mathcal{R}\sigma_1^2\langle f_{\rm NL}^2\rangle]^{1/2}$,
with empirical $\langle f_{\rm NL}^2\rangle=3.40\times10^5$.
Here $\mathcal{R}=1$ retains the fitted error and $\mathcal{R}=0$ removes its amplitude-dependent term. The illustrative choices $0.5$, $0.2$ and $0.1$ are motivated by published variance reductions from realization-dependent normalization, without and with cleaning of the late-time integrated Sachs--Wolfe contribution~\cite{Creminelli:2006gc,Smith:2012ta}. They are not estimates of $\mathcal{R}$ for our simulations. At $\mathcal{R}=0.5$, the projected RMSEs remain above the DS point estimates in every condition. At $\mathcal{R}=0.1$, their differences from DS range from $-2.3$ to $+0.8$.

\medskip
These projections are not measurements of an improved estimator, which we have not implemented. Applying a variance-reduction factor to the fitted second moment assumes that its amplitude-dependent term is predominantly variance, and that the amplitude-independent term remains unchanged. Neither assumption has been verified here. Nor have we established the appropriate reduction for our cosmology, resolution, noise or masking. The bootstrap intervals describe sampling uncertainty conditional on the fit and the chosen $\mathcal{R}$, excluding uncertainty in these assumptions. The exercise illustrates how the full-range gap could change, without predicting the performance of a realization-normalized estimator or establishing that ISW cleaning is necessary to close it.

\begin{table}[bt]
\centering
\begin{tabular}{lccccc}
\toprule
 & & & \multicolumn{3}{c}{Projected KSW RMSE at residual fraction $\mathcal{R}$} \\
\cmidrule(lr){4-6}
Condition & $\sigma_0$ & $10^{2}\sigma_1$ & $\mathcal{R}=0.5$ & $\mathcal{R}=0.2$ & $\mathcal{R}=0.1$ \\
\midrule
clean            & $53.6^{+7.8}_{-9.4}$ & $15.6^{+1.7}_{-1.8}$ & $83.5^{+6.5}_{-6.4}$ & $67.2^{+6.2}_{-6.7}$ & $60.8^{+6.7}_{-7.5}$ \\
+ noise          & $53.8^{+6.8}_{-8.0}$ & $15.0^{+1.6}_{-1.6}$ & $82.1^{+5.1}_{-5.2}$ & $66.6^{+5.2}_{-5.8}$ & $60.5^{+5.9}_{-6.6}$ \\
+ masking        & $65.2^{+8.6}_{-10.7}$ & $17.2^{+2.3}_{-2.3}$ & $96.4^{+7.0}_{-7.1}$ & $79.2^{+6.5}_{-7.1}$ & $72.5^{+7.3}_{-8.4}$ \\
+ noise, masking & $77.1^{+6.9}_{-7.2}$ & $16.0^{+1.4}_{-1.5}$ & $101.5^{+5.5}_{-5.9}$ & $87.7^{+5.8}_{-6.1}$ & $82.6^{+6.2}_{-6.6}$ \\
\bottomrule
\end{tabular}
\caption{Coefficients of the conditional-MSE fit in Eq.~\eqref{eq:excess-variance} and illustrative full-range RMSE projections at fixed residual fractions $\mathcal{R}$. Errors delimit $95\%$ sky-bootstrap intervals conditional on the assumed model and $\mathcal{R}$. They exclude uncertainty in how an unimplemented realization-dependent normalization would modify the errors.}
\label{tab:excess-variance}
\end{table}

\section{Exploratory per-map prediction intervals}
\label{sec:uncertainty}

Intervals for a single prediction answer a different question from confidence intervals on RMSE. As a supplementary diagnostic, we compare constant-width residual bands with bands normalized by an amplitude-dependent scale $\hat\sigma(|\hat f_{\rm NL}|)$, estimated by isotonic regression of absolute residuals.

\medskip
The existing calculation partitions the test maps into calibration and evaluation halves and repeats this procedure over $100$ random partitions. For scores $s=|\hat f_{\rm NL}-f_{\rm NL}|/\hat\sigma$, its calibration threshold is the order statistic of rank $\lceil(n_{\rm cal}+1)(1-\alpha)\rceil$ at $\alpha=0.05$. Setting $\hat\sigma=1$ gives the constant-width version. This is the standard finite-sample threshold used by split conformal prediction~\cite{lei2018distribution,angelopoulos2023conformal,Araz:2025vuw}, but a formal coverage guarantee also requires the appropriate exchangeability and fitting conditions.

\medskip
Two features of the present calculation prevent us from invoking that guarantee directly. First, the partition is over maps, so rotations of the same underlying sky can enter both calibration and evaluation. Second, the normalized variant fits $\hat\sigma$ on the same calibration residuals used to set the score threshold. The values in Table~\ref{tab:conformal} are therefore retained as exploratory empirical diagnostics, not as validated distribution-free prediction intervals.

\begin{table}[bt]
\centering
\small
\begin{tabular}{llrrrr}
\toprule
& & \multicolumn{2}{c}{Mean width} & & Coverage deviation \\
\cmidrule(lr){3-4}
Condition & Model & Constant & Normalized & Change & Constant $\to$ normalized \\
\midrule
clean & KSW & 435.3 & 374.6 & $-13.9\%$ & $0.051 \to 0.017$ \\
& HCNN & 246.1 & 247.3 & $+0.5\%$ & $0.019 \to 0.019$ \\
& DS & 243.1 & 241.5 & $-0.7\%$ & $0.015 \to 0.014$ \\
\midrule
+ noise & KSW &
431.5 & 381.6 & $-11.6\%$ & $0.055 \to 0.018$ \\
& DS & 245.1 & 248.0 & $+1.2\%$ & $0.026 \to 0.019$ \\
\midrule
+ masking & KSW &
480.1 & 436.5 & $-9.1\%$ & $0.054 \to 0.016$ \\
& DS & 288.1 & 287.6 & $-0.2\%$ & $0.019 \to 0.016$ \\
\midrule
+ noise, masking & KSW &
483.7 & 469.2 & $-3.0\%$ & $0.054 \to 0.021$ \\
& DS & 333.8 & 332.7 & $-0.3\%$ & $0.018 \to 0.016$ \\
\bottomrule
\end{tabular}
\caption{Exploratory nominal-$95\%$ prediction bands averaged over $100$ map-level calibration/evaluation partitions. Widths are in units of $f_{\rm NL}$. The last column is the RMS departure from $0.95$ of empirical coverage across bins in $|f_{\rm NL}|$, not coverage itself. Overall empirical coverage ranges from $0.949$ to $0.952$ for constant-width bands and from $0.944$ to $0.950$ for normalized bands. These empirical values do not establish a finite-sample or conditional-coverage guarantee.}
\label{tab:conformal}
\end{table}

\medskip
Within this diagnostic, amplitude normalization reduces KSW's mean width by $3$--$14\%$ and reduces the binned coverage deviation by a factor of $2.5$--$3.3$, whereas the changes for the reported network configurations are small. For KSW on clean maps, normalization increases the lowest binned coverage from $0.869$ to $0.907$. Across the four conditions, the minimum increases from $0.85$--$0.87$ to $0.91$--$0.92$, but undercoverage remains in some amplitude bins in every condition. The reduced amplitude dependence is also accompanied by slightly lower marginal coverage, particularly for KSW.

\medskip
On clean maps, KSW has heavier-tailed residuals, with excess kurtosis $+1.5$, compared with approximately $-0.1$ for HCNN and DS. This motivates constructing bands from empirical residual quantiles rather than assuming a Gaussian distribution with the measured standard deviation. The different responses to amplitude normalization are consistent with the residual patterns in Figure~\ref{fig:preds_residuals}. They do not show that all maps have the same intrinsic difficulty, or that other features cannot support useful per-map uncertainty estimates.

\medskip
Before using these bands for inference, the procedure should be re-evaluated with disjoint sky-level fitting, calibration and evaluation sets, and a calibration unit and score construction appropriate to clustered rotations. Fitting the scale model separately is necessary but does not by itself resolve the cluster-exchangeability issue. Coverage should then be evaluated both marginally and within signal-amplitude bins. Repeated partitions do not create additional independent skies.

\section{Sensitivity to the training range}
\label{app:training-range}

To examine the role of the training distribution, DS is trained on clean maps with uniform target half-widths $1000$, $500$, $200$ and $50$, using five runs per range. These are training distributions, not alternative observational priors. Table~\ref{tab:prior_width} retains the results of this control.

\begin{table}[bt]
\centering
\small
\begin{tabular}{lrrrr}
\toprule
Training range & Own-range RMSE & Slope $s$ & RMSE at zero &
Rescaled RMSE \\
\midrule
$[-1000,1000]$ & 61.95 & 0.982 & 59.60 & $60.70 \pm 0.59$ \\
$[-500,500]$   & 58.29 & 0.939 & 55.60 & $58.77 \pm 1.00$ \\
$[-200,200]$   & 53.13 & 0.778 & 55.64 & $70.01 \pm 1.50$ \\
$[-50,50]$     & 29.14 & 0.000 & 0.05  & --- \\
\bottomrule
\end{tabular}
\caption{Five-run DS ensembles trained over different target ranges on clean maps. Own-range RMSE is evaluated over each configuration's own range and is not directly comparable between rows. The last column retains the reported RMSE at zero after affine response rescaling, with delete-one-run standard errors. Its calibration convention requires the check described below. No rescaling is defined for the constant-prediction case.}
\label{tab:prior_width}
\end{table}

\medskip
The raw RMSE at zero decreases from $59.6$ to about $55.6$ as the half-width decreases to $500$ and $200$, while the fitted response slope decreases from $0.982$ to $0.939$ and $0.778$. Thus a smaller zero-signal error accompanies a reduced response to nonzero signal. The reported rescaled errors do not approach the full-sky Fisher uncertainty of $46.8$. This control does not establish that the training range is irrelevant, or that the remaining gap is an irreducible limit of the architecture.

\medskip
For a fitted forward response $\hat f_{\rm NL}\simeq s f_{\rm NL}+b$, undoing the affine response uses $(\hat f_{\rm NL}-b)/s$. Fitting the truth on the predictions instead defines a different regression and does not justify this inverse formula.
The saved calibration procedure still requires verification of the regression direction and separation of calibration from evaluation data. We therefore do not interpret the rescaled column as independently calibrated precision.

\medskip
At half-width $50$, all five runs remain on the constant-prediction plateau throughout the $300$-epoch budget. Their predictions have standard deviation $8\times10^{-4}$, and the own-range RMSE of $29.14$ is close to the constant-zero reference $100/\sqrt{12}=28.87$. This is a failure to learn a usable response under the tested optimization setup. It is not evidence that the gradient must vanish or that learning on a narrow range is impossible.

\clearpage

\bibliography{bibv2}{}
\bibliographystyle{JHEP}

\end{document}